\documentclass[aps,prd,reprint,twocolumn,superscriptaddress,nofootinbib]{revtex4-2}

\usepackage{amsmath,amssymb,bm,mathtools}
\usepackage{graphicx}
\usepackage{booktabs}
\usepackage{xcolor}
\usepackage{xurl}
\usepackage[hidelinks]{hyperref}
\allowdisplaybreaks

\newcommand{\mpl}{M_{\rm Pl}}

\newcommand{\mpbh}{M_{\rm PBH}}
\newcommand{\OmGW}{\Omega_{\rm GW}}
\newcommand{\PR}{\mathcal{P}_{\mathcal R}}
\newcommand{\rH}{r_{\rm H}}

\newcommand{\fPBH}{f_{\rm PBH}}
\newcommand{\GeV}{\,\mathrm{GeV}}
\newcommand{\gram}{\,\mathrm{g}}

\newcommand{\revision}[1]{#1}
\newcommand{\newblue}[1]{#1}
\newcommand{\revA}[1]{#1}
\newcommand{\revB}[1]{#1}
\newenvironment{revBblock}{}{}
\newcommand{\revC}[1]{#1}

\begin{document}

\title{Primordial Black Holes in Dark Dimensions: From Quantum Evaporation to Gravitational-Wave Signatures}
\author{Waqas Ahmed}
\email{waqasmit@hbpu.edu.cn}
\affiliation{Center for Fundamental Physics, School of Artificial Intelligence, Hubei Polytechnic University, Huangshi 435003, China}
\author{George K. Leontaris}
\affiliation{Department of Physics, University of Ioannina, 45110 Ioannina, Greece}

\begin{abstract}
\revision{Primordial black holes (PBHs) provide a rare setting in which short-distance gravity, early-universe cosmology, and gravitational-wave astronomy can be examined within one common framework. In dark-dimension scenarios this connection becomes especially interesting because the compactification scale, the Kaluza--Klein (KK) spectrum, and the effective gravitational cutoff are all linked to the same higher-dimensional construction. We review primordial black holes in $D=4+n$ dimensions, with emphasis on the phenomenologically relevant five- and six-dimensional realizations. We first summarize compactification relations, KK thresholds, and the thermodynamics of static and rotating higher-dimensional black holes, including the astrophysical bounds on the compactification radius. We then examine how the memory-burden effect, a hypothesized and not yet established quantum correction to Hawking evaporation, could prolong the evaporation time, and we confront this possibility with diffuse gamma-ray and early-universe energy-injection limits. We next discuss PBH formation and abundance, stressing the distinction between survival to the present epoch and a genuinely allowed all-dark-matter window\revB{, and we make explicit the mass range over which a four-dimensional formation history and a higher-dimensional black-hole description can be used together}. On the cosmological side, we review the standard radiation-era mapping between the primordial curvature spectrum and scalar-induced gravitational waves (SIGWs), clarifying where that familiar four-dimensional treatment remains a useful benchmark and where a full higher-dimensional analysis would be required. We compare illustrative PBH and gravitational-wave (GW)} benchmarks with spectral-distortion limits, abundance arguments, pulsar-timing data, and future detector reach, and identify the main ingredients still needed for a quantitative test of dark-dimension PBHs: a consistent formation history, an emission model including the relevant brane and bulk channels, and a treatment of massive KK tensor modes.
\end{abstract}

\maketitle

%=======================================================================
\section{Introduction}
\label{sec:intro}

The possibility of large extra dimensions connects the hierarchy of gravitational scales with the physics of the early Universe. In this section we first outline the motivation for the dark dimension, then review the developments in primordial black-hole physics that motivate the present synthesis, before specifying its scope and conventions.

\subsection{Motivation: The Dark Dimension}
\label{sec:intro-motivation}
%=======================================================================
%The nature of dark matter and the unexpectedly small observed vacuum-energy density are two outstanding problems of fundamental physics. 

Two long-standing questions at the intersection of particle physics and cosmology concern the nature of dark matter and the origin of the small positive cosmological constant $\Lambda$. \revA{Throughout this review we use natural units, $\hbar=c=k_B=1$, together with the reduced Planck mass $M_{\rm Pl}=(8\pi G)^{-1/2}\simeq2.435\times10^{18}\,\mathrm{GeV}$. In the cosmological-constant interpretation of dark energy, the associated vacuum energy density is $\rho_\Lambda=\Lambda c^2/(8\pi G)$, which in these units reads $\rho_\Lambda=M_{\rm Pl}^2\Lambda$; it dominates the present energy content of the Universe. Its smallness is a statement about a dimensionless ratio and is therefore independent of the choice of units. The observed value is $\rho_\Lambda\approx5\times10^{-10}\,\mathrm{J\,m^{-3}}$~\cite{Planck2018}, whereas the natural cutoff of a quantum-field-theoretic estimate is the Planck energy density, $\rho_{\rm Pl}=m_{\rm Pl}c^2/l_{\rm Pl}^3=c^7/(\hbar G^2)\approx5\times10^{113}\,\mathrm{J\,m^{-3}}$, with $m_{\rm Pl}=(\hbar c/G)^{1/2}$ and $l_{\rm Pl}=(\hbar G/c^3)^{1/2}$. The ratio of the observed to the estimated value is therefore $\rho_\Lambda/\rho_{\rm Pl}\approx10^{-123}$~\cite{Weinberg1989,Martin2012}. Equivalently, since $\rho_{\rm Pl}=(8\pi)^2M_{\rm Pl}^4$ in natural units, the comparison with the reduced Planck mass gives $\rho_\Lambda/M_{\rm Pl}^4\sim10^{-120}$. The corresponding energy scale, $\rho_\Lambda^{1/4}\simeq2.2\,\mathrm{meV}$, lies far below most characteristic particle-physics scales.} \revB{Intriguingly, this scale is close to the neutrino mass scale inferred from oscillations (the square root of the solar mass-squared difference is about $8.6\,\mathrm{meV}$), which motivates asking whether the two sectors share a physical origin.}

Large extra dimensions were originally proposed as a way to address the electroweak–Planck hierarchy. In these constructions, Standard Model fields are localized on a brane with four spacetime dimensions, while gravity propagates through the higher-dimensional bulk \cite{ADD1998,Antoniadis1998,ADD1999,OverduinWesson1997,FloratosLeontaris1999}. At distances large compared with the compactification radii, the gravitational field appears four-dimensional\revB{ (4D; similarly, 5D and 6D denote five- and six-dimensional)}. For a flat, unwarped compactification with $n$ extra dimensions of total volume $V_n$, the four-dimensional Planck mass obeys $M_{\rm Pl}^2=M_{4+n}^{\,n+2}V_n$, where $M_{4+n}$ is the fundamental gravitational scale. A large compactification volume can therefore account for the weakness of four-dimensional gravity even if the fundamental scale is much lower than $M_{\rm Pl}$. The viability of a given model depends on the compactification geometry and on how its bulk modes affect short-distance gravity, stellar energy loss, and cosmological evolution \cite{LeeEtAl2020,HardyEtAl2026,FriedlanderEtAl2022}.

The Swampland program, which seeks to identify which low-energy effective theories can be embedded in a consistent quantum theory of gravity, offers a different motivation for a large extra dimension \cite{Vafa2005,OoguriVafa2007,OoguriEtAl2019,Palti2019,VanBeest2022,Agmon2022}. Montero, Vafa, and Valenzuela proposed that a distance-type conjecture relates a small positive vacuum energy density to a tower of light states \cite{MonteroVafaValenzuela2023}. If the tower consists of Kaluza\revB{--}Klein \revB{(KK) }excitations, its mass spacing is set by the inverse compactification radius. In their proposal, the observed value of $\rho_\Lambda$ then points to a single extra dimension of roughly micrometre size. The tower also lowers the species scale, the energy at which the four-dimensional effective description of gravity loses validity. If light fermions propagate in the bulk and couple to Standard Model neutrinos on the brane, they provide a possible link between the compactification and neutrino mass scales. The resulting \emph{dark dimension} scenario gives a common setting in which to investigate neutrino masses, dark-matter candidates, and the evolution and observable signatures of primordial black holes (PBHs). These connections depend on the underlying quantum-gravity conjecture and, for quantitative predictions, on how the extra dimension is stabilized and how the bulk fields couple to the Standard Model.

\subsection{Primordial Black Holes in Higher Dimensions: State of the Art}
\label{sec:intro-pbh}
PBHs are of particular interest because they may form before ordinary stellar evolution, directly from sufficiently large primordial density perturbations, phase transitions, or other early-universe processes. The basic mechanism was considered in the pioneering work of Hawking and of Carr and Hawking \cite{Hawking1971,CarrHawking1974}. PBHs' possible abundance has been studied extensively in view of evaporation, microlensing, dynamical effects, accretion, the cosmic microwave background (CMB), and constraints on primordial perturbations \cite{CarrEtAl2010,CarrEtAl2021,CarrKuhnel2020,CarrEtAl2024,CarrKuhnelSandstad2016}\revC{~\cite{Khlopov2010}}. \revC{Comprehensive overviews of PBH formation mechanisms and of the resulting cosmological constraints are given in Refs.~\cite{Khlopov2010,CarrEtAl2021}. Among the earliest of these constraints is the effect of PBH evaporation on the primordial light-element abundances, first analyzed by Zeldovich, Starobinsky, Khlopov, and Chechetkin~\cite{Zeldovich1977}.} A decisive issue for low-mass PBHs is Hawking radiation: in the \revB{4D} semiclassical description sufficiently light black holes lose their mass before the present epoch \cite{Bekenstein1973,Hawking1975,Hawking1976}. The evaporation history may change dramatically if the black-hole horizon is much smaller than the size of a compact dimension, so that the near-horizon geometry becomes higher-dimensional \cite{Tangherlini1963,MyersPerry1986,EmparanReall2008,Kanti2004}.

Anchordoqui, Antoniadis, and L\"ust first analyzed PBH dark matter within the original single-dark-dimension framework \cite{Anchordoqui2022}. Subsequent work revisited the gamma-ray bounds from brane-localized emission, discussed near-extremal configurations, and examined the possibility that black holes escape into the bulk \cite{Anchordoqui2024More,Anchordoqui2024Extremal,Anchordoqui2024Bulk}. An extension with two micron-scale dark directions, which is a distinct higher-dimensional realization of the original one-dimensional proposal, has also been investigated~\cite{Anchordoqui2025Two,AnchordoquiEtAl2023Lambda}. These developments emphasize that the higher-dimensional black-hole mass range, survival time, and observational visibility depend not only on the integer number of dimensions but also on the compact geometry, field localization, black-hole motion, and radiative degrees of freedom.

\revision{A recent line of work focuses on whether the information stored in black-hole microstates can impede evaporation once a substantial fraction of the initial mass has been radiated, an effect known as the \emph{memory burden}.} The underlying idea is motivated by many-body and quantum-portrait descriptions of black holes \cite{DvaliGomez2013,DvaliEtAl2020,DvaliEtAl2024}. Phenomenological implementations have explored whether the suppression changes the PBH dark-matter window and its associated gravitational-wave \revB{(GW) }signals \cite{AlexandreEtAl2024,KohriTeradaYanagida2025}. Rotating \revB{5D} PBHs and charged \revB{6D} configurations have been investigated, including the interplay between standard Hawking emission, near-extremality, and the memory-burden Ansatz~\cite{LeontarisPrampromis2026Five,LeontarisPrampromis2026Six}. Recently, related work by the authors~\cite{AhmedLeontaris2026Five,AhmedLeontaris2026Six} examines scalar-induced gravitational waves from rotating 5D PBHs and extends the discussion to PBH dark matter, gravitational waves, and prospective collider signatures in two dark dimensions.
%The quantum memory-burden prescription is not a confirmed modification of Hawking radiation; its predictions should therefore be displayed alongside the ordinary evaporation baseline.

A particularly attractive observational channel follows from the connection between PBH formation and scalar-induced gravitational waves (SIGWs). If enhanced primordial curvature perturbations seed a PBH population, the same scalar perturbations act as quadratic sources for tensor modes even when primordial tensor perturbations are negligible \cite{AnandaClarksonWands2007,BaumannEtAl2007,SaitoYokoyama2009,KohriTerada2018,InomataNakama2019,PiSasaki2020,Domenech2021}. The resulting stochastic gravitational-wave spectrum probes the characteristic comoving scale, the width and amplitude of the perturbations, and the expansion history between horizon re-entry and today. Measurements from pulsar timing arrays and prospective interferometers provide complementary sensitivity over a very wide frequency interval \cite{NANOGrav2023,NANOGravNewPhysics2023,EPTA2023,LISA2017,SetoKawamuraNakamura2001,YagiSeto2011}. Yet, a detection of SIGWs would not by itself establish that the generating PBHs occupy a particular extra-dimensional theory; a convincing interpretation requires the PBH population, the evaporation channel, and any massive higher-dimensional tensor excitations to be treated consistently.

Recent developments make a critical synthesis particularly timely. Reference~\cite{AnchordoquiBedroyaLust2026} argued that, within the original single-dark-dimension framework and subject to its quantum-gravity assumptions, several familiar PBH formation mechanisms produce \revB{5D} rather than \revB{4D} holes. At the same time, a growing body of work has challenged the assumption that a long-lived memory-burdened remnant can automatically account for all of the dark matter. For example, the duration of the transition into the suppressed phase, the prompt radiation emitted beforehand, and the reactivation of Hawking emission by mergers can alter the diffuse photon and cosmological constraints \cite{MontefalconeEtAl2026,ChaudhuriKohriThoss2025,DondariniEtAl2025,Chianese2025Gamma}. In addition, a general PBH review issued in 2026 emphasizes that observational bounds on monochromatic populations do not, in general, directly apply to extended mass functions \cite{CarrIovinoEtAl2026}.

% [Referee 2, comment 1] DESI paragraph removed from the Introduction; see Section 1.3.

Table~\ref{tab:literature} summarizes representative studies of PBHs in dark-dimension scenarios and memory-burden phenomenology, distinguishing the reported survival thresholds from observationally allowed dark-matter intervals.

\begin{table*}[t]
\centering
\caption{\revB{Representative studies of PBHs in dark-dimension scenarios and of memory-burden phenomenology. The quoted mass ranges are those reported in the original works under their own assumptions (fundamental-scale convention, localization, emission channels, constraints included); they are not mutually consistent exclusion limits, and lifetime survival should not be read as an allowed all-dark-matter window. The last column indicates where each issue is discussed in this review.}}
\label{tab:literature}

\color{black}\footnotesize
\setlength{\tabcolsep}{4pt}%
\renewcommand{\arraystretch}{1.10}%
\begin{tabular}{@{}p{0.10\linewidth}p{0.16\linewidth}p{0.17\linewidth}p{0.25\linewidth}p{0.25\linewidth}@{}}
\toprule
\textbf{Ref.} & \textbf{Setup} & \textbf{Evaporation ingredients} & \textbf{Reported mass range / result} & \textbf{Main caveat; section} \\
\midrule
\cite{MonteroVafaValenzuela2023} & Dark dimension, $D=5$, $R\sim\mu$m & --- & $\rho_\Lambda$ fixes a light KK tower and $R\sim\rho_\Lambda^{-1/4}$ & Conjecture-based; coefficient not unique; Section~\ref{sec:general} \\
\cite{Anchordoqui2022} & 5D, brane-localized Schwarzschild & Standard 5D Hawking & All dark matter down to $\sim10^{14}$\,g & Superseded by Ref.~\cite{Anchordoqui2024More}; Section~\ref{sec:windows} \\
\cite{Anchordoqui2024More} & 5D, brane-localized & Hawking; memory burden with $p=1$ tested & All dark matter for $10^{15}\lesssim M/\mathrm{g}\lesssim10^{21}$; memory burden opens no new window & Galactic MeV diffuse $\gamma$-rays decisive; Section~\ref{sec:gamma} \\
\cite{Anchordoqui2024Bulk} & 5D, bulk-localized & Brane photon flux reduced & Allowed interval starting near $10^{11}$\,g & Invisible energy still constrained; Section~\ref{sec:windows} \\
\cite{AnchordoquiBedroyaLust2026} & 5D formation & --- & Inflationary, phase-transition and string-loop PBHs are generically 5D & Relies on dark-dimension quantum-gravity assumptions; Section~\ref{sec:windows} \\
\cite{LeontarisPrampromis2026Five,AhmedLeontaris2026Five} & 5D, rotating & Spin-down + memory burden ($p=2$) & Survival for $M_i\gtrsim10^{10}$\,g; SIGW benchmarks & Sub-TeV $\gamma$-ray, BBN and CMB limits with 5D spectra still to be applied; Sections~\ref{sec:gamma}, \ref{sec:gws} \\
\cite{LeontarisPrampromis2026Six,AhmedLeontaris2026Six} & 6D, two dark dimensions, $M_6\sim10$\,TeV & Charge, near-extremality, memory burden ($p=2$) & Survival down to $\sim10^{-3}$\,g; GW and collider benchmarks & Formation outside the 4D window (Section~\ref{sec:windows}); stellar-cooling tension (Section~\ref{sec:cooling}) \\
\cite{MontefalconeEtAl2026,ChaudhuriKohriThoss2025,DondariniEtAl2025,Chianese2025Gamma} & 4D memory-burden phenomenology & Transition duration, prompt emission, mergers & BBN, CMB, $\gamma$-ray and merger limits narrow the 4D memory-burden windows & Must be rescaled to the 5D/6D $T_H(M)$; Section~\ref{sec:gamma} \\
\bottomrule
\end{tabular}

\end{table*}
 
%Our main focus in this review is the fate of the primordial black holes and the associated gravitational wave spectrum, in Figure~\ref{fig:overview} we summarize two linked but logically distinct diagnostics: whether the adopted evaporation law predicts survival to the present, and whether the cosmological tensor calculation operates below or above the benchmark Kaluza--Klein (KK) threshold. The first is a statement about black-hole evolution, whereas the second concerns the consistency of a massless-tensor zero-mode approximation during primordial production. The colored frequency intervals are only approximate detector coverage and should not be interpreted as exclusion boundaries. The broad survival background is deliberately \emph{not} identified with an observationally established all-dark-matter region.

\subsection{Scope, Conventions, and Outline}
\label{sec:intro-scope}
\revB{Our focus is the observational chain that links (i) the compactification and its KK spectrum (Section~\ref{sec:general}), (ii) the thermodynamics of the higher-dimensional black holes that can form in it (Section~\ref{sec:bh}), (iii) their evaporation history, including the hypothesized memory-burden phase and the gamma-ray, Big Bang nucleosynthesis (BBN) and CMB limits that constrain it (Section~\ref{sec:memory}), (iv) their formation and abundance, including the mass range over which a 4D formation history and a higher-dimensional black-hole description are simultaneously valid (Section~\ref{sec:formation}), and (v) the SIGWs that accompany their formation (Section~\ref{sec:gws}). Section~\ref{sec:discussion} summarizes which links of this chain are established, which are model dependent, and which remain open. We use natural units $\hbar=c=k_B=1$ and the reduced Planck mass throughout; each acronym is defined at its first appearance in the main text and collected in the Abbreviations list at the end of the paper. All benchmarks assume a standard radiation-dominated background at PBH formation and a $\Lambda$CDM late-time cosmology. Recent indications of evolving dark energy from DESI baryon-acoustic-oscillation data, whose possible relation to Swampland constraints is reviewed in Ref.~\cite{Anchordoqui:2026hys}, concern only the late Universe and do not enter the PBH and SIGW calculations presented here.}

\begin{figure*}[t]
 \centering

 \centering
 \includegraphics[width=\textwidth,height=.46\textheight,keepaspectratio]{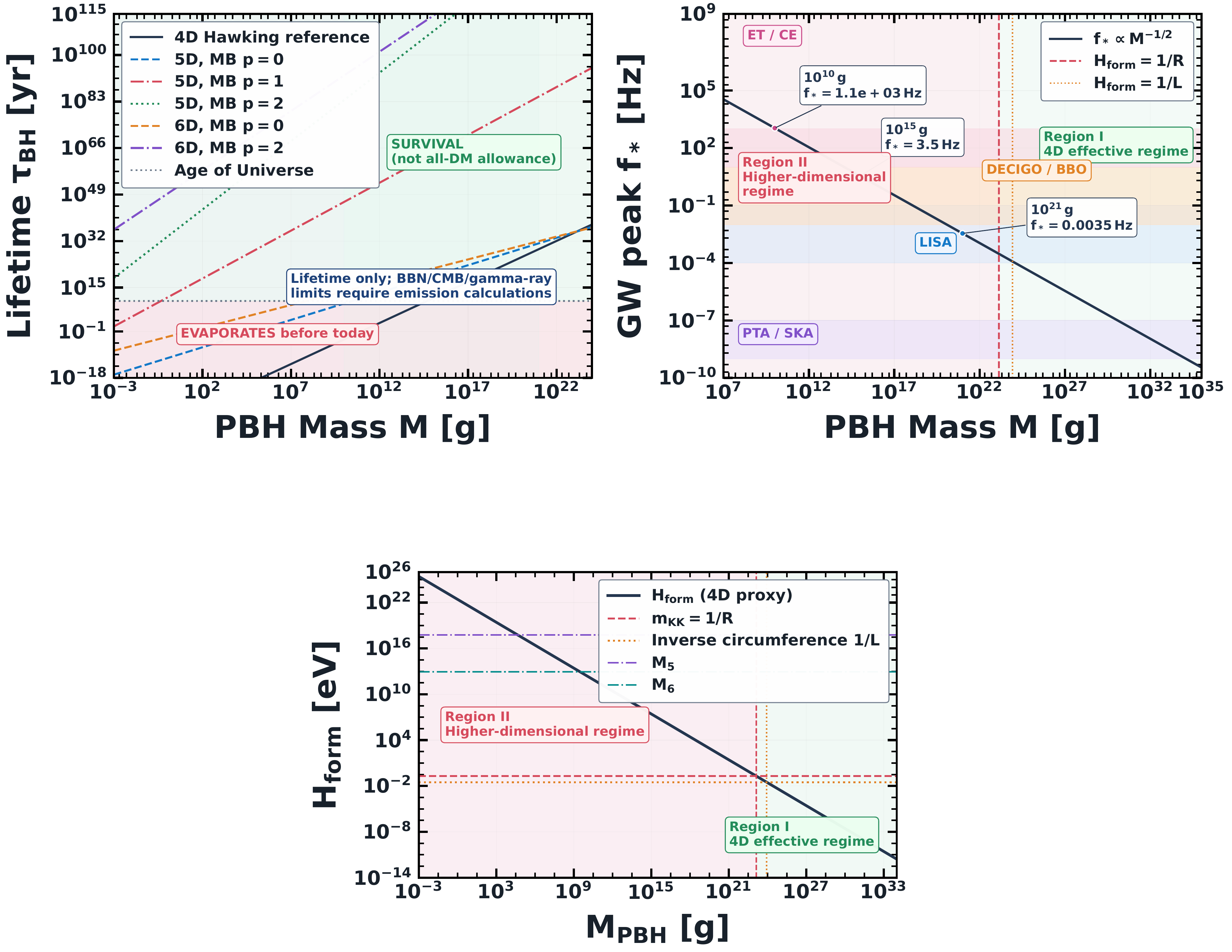}

 \caption{\revision{Composite overview of the three benchmark diagnostics used throughout this review. \textbf{Upper left:} representative 4D Hawking and 5D/6D memory-burden lifetime curves; the cosmic-age line separates prompt evaporation from \emph{lifetime} survival under the stated phenomenological prescription. The shading does not incorporate the full BBN, gamma-ray, CMB, lensing, or PBH-abundance likelihoods. \textbf{Upper right:} standard radiation-era 4D benchmark mapping between PBH mass and characteristic scalar-induced-GW peak frequency, together with schematic detector-frequency bands. The vertical markers indicate the compactification benchmarks $H_{\rm form}=1/R$ and $H_{\rm form}=1/L$ with $L=2\pi R$, while Region~I (4D Effective Regime) and Region~II (Higher-Dimensional Regime) are defined by $H_{\rm form}<1/R$ and $H_{\rm form}>1/R$, respectively. \textbf{Lower center:} inferred formation Hubble scale versus PBH mass in the same 4D horizon-collapse benchmark, compared with the KK gap and representative higher-dimensional gravitational scales. The lower panel is a regime-of-validity diagnostic: it warns against extrapolating the conventional 4D formation relation above the assumed effective cutoff, but it does not exclude alternative higher-dimensional PBH formation mechanisms.} \revB{The lifetime curves use $S_{\rm ref}=1$ in Eq.~\eqref{eq:memoryansatz} and indicate survival only; ``MB'' in the legend denotes memory burden and ``DM'' dark matter. For brane-localized 5D black holes, diffuse gamma-ray limits restrict an all-dark-matter population to $10^{15}$--$10^{21}$\,g, and memory burden with $p=1$ does not extend this interval~\cite{Anchordoqui2024More} (Section~\ref{sec:gamma}). The KK markers use the reference radius $R=1\,\mu$m; for the cooling-compatible benchmark $R=0.3\,\mu$m the boundary $H_{\rm form}=1/R$ moves to $\simeq4\times10^{22}$\,g (see Section~\ref{sec:cooling}). Sub-gram 6D masses lie outside the range in which the 4D formation mapping applies (Section~\ref{sec:windows}).}}
 \label{fig:overview}
\end{figure*}

Figure~\ref{fig:overview} summarizes two related but logically distinct questions: whether primordial black holes survive to the present under the adopted evaporation law, and whether the characteristic physical scales relevant to primordial tensor production lie below or above the benchmark KK threshold. The former concerns black-hole evolution, whereas the latter assesses the regime of validity of a \revB{4D} description retaining only the massless tensor zero mode. Above the KK threshold, additional modes and higher-dimensional dynamics may need to be included. The shaded frequency bands indicate approximate detector coverage, rather than observational exclusion limits. Likewise, the region marked as allowing PBH survival does not, by itself, establish that these black holes can account for all of the dark matter; this requires a separate assessment of their abundance and observational constraints.

%The aim here is not to choose a preferred phenomenological prescription in advance, but to exhibit precisely which assumptions are needed to support each conclusion.
%An essential conceptual separation guides this review. The quantum state and subsequent Hawking emission of a PBH are local black-hole questions; its formation mass and number density depend on the global cosmological expansion and the primordial perturbations. A single physical scenario must specify both, but it is not legitimate to use a higher-dimensional evaporation formula and a four-dimensional cosmological formation formula over an unrestricted mass range without checking the corresponding energy scales. Likewise, scalar-induced gravitational waves directly probe the primordial scalar statistics and propagation of tensor modes; their measured spectrum does not by itself determine the PBH evaporation law. The different links in this chain offer an opportunity for consistency tests, but they must be analyzed independently before they are combined.

% [Referee 2, comment 1] former outline paragraph replaced by Section 1.3.
Throughout, the illustrative figures collected in the companion computational notebook should be understood as transparent benchmark comparisons, rather than new global likelihood analyses or uniform reconstructions of all earlier publications.

%=======================================================================
\section{Dark-Dimension Gravity in General Spacetime Dimension}
\label{sec:general}
%=======================================================================

The compactification geometry determines both the effective gravitational scale and the spectrum of Kaluza--Klein states. We establish these relations for the five- and six-dimensional benchmarks, discuss the domain of the higher-dimensional approximation, and then examine the astrophysical constraints on the compactification radius.

\subsection{Compactification and the Kaluza--Klein Spectrum}
\label{sec:general-kk}
We consider a theory with $D=4+n$ spacetime dimensions, where $n\geq 1$ compact spatial directions supplement the four noncompact dimensions. Let the higher-dimensional coordinates be $X^M=(x^\mu,y^a)$, with $\mu=0,\ldots,3$ and $a=1,\ldots,n$. A useful starting point is the Einstein--Hilbert action with a possible bulk cosmological term and localized matter,
\begin{equation}
 \begin{gathered}
 S=\frac{1}{16\pi G_D}\int d^{4+n}X\,\sqrt{-g_D}\left(\mathcal R_D-2\Lambda_D\right)\\
 \qquad{}+S_{\mathrm{bulk\ matter}}+S_{\mathrm{brane}}.
 \end{gathered}
 \label{eq:action}
\end{equation}
Here $G_D$ is the $D$-dimensional Newton constant, $\Lambda_D$ denotes the bulk cosmological constant, and the last terms allow matter fields either to propagate in the bulk or to reside on a \revB{4D} brane. We use natural units $\hbar=c=k_B=1$ and define a reduced fundamental gravitational scale through
\begin{equation}
 \begin{gathered}
 \frac{1}{8\pi G_D}\equiv M_D^{D-2},\\
 \mpl=(8\pi G_4)^{-1/2}\simeq 2.435\times 10^{18}\GeV.
 \end{gathered}
 \label{eq:newton}
\end{equation}
Different articles adopt either a reduced or an unreduced higher-dimensional Planck scale; order-one factors in quoted values of $M_D$ must therefore be compared using a consistent convention.

For an un-warped product metric and an internal compact space $\mathcal K_n$ of physical volume $V_n$, integrating the Einstein--Hilbert term over the compact coordinates gives
\begin{equation}
 \mpl^2=M_D^{n+2}V_n~.
 \label{eq:planckmatching}
\end{equation}
For a flat isotropic $n$-torus with equal coordinate radii $R$, the internal volume is $V_n=(2\pi R)^n$, whereas for a generic internal manifold one should use its actual physical volume. Warping, brane-localized Einstein terms, moduli-dependent factors, and nontrivial localization of gravity modify this simplest matching relation \cite{ADD1998,Antoniadis1998,ADD1999,MaartensKoyama2010}. Equation~\eqref{eq:planckmatching} captures a central principle: the gravitational scale probed in a local black-hole experiment need not equal the \revB{4D} reduced Planck mass if gravity has access to a sufficiently large compact volume.

The Kaluza--Klein decomposition offers a second perspective on the same physics. For a field propagating on a circle,
\begin{equation}
 \begin{gathered}
 \Phi(x,y)=\frac{1}{\sqrt{2\pi R}}\sum_{m\in\mathbb Z}\phi_m(x)e^{imy/R},\\
 m_{\mathrm{KK},m}^2=m_0^2+\frac{m^2}{R^2}.
 \end{gathered}
 \label{eq:kk5}
\end{equation}
For two equal flat compact directions,
\begin{equation}
 m_{\mathrm{KK},\bm m}^2=m_0^2+\frac{m_1^2+m_2^2}{R^2},\qquad
 \bm m=(m_1,m_2)\in\mathbb Z^2.
 \label{eq:kk6}
\end{equation}
The gravitational KK tower is therefore sensitive to the shape and size of $\mathcal K_n$. On a torus with equal radii, the first nonzero mass is $1/R$; this is not identical to $1/L$ when the circumference is defined as $L=2\pi R$. Since small numerical factors can become significant in a transition between four- and higher-dimensional calculations, it is essential to state which of these lengths is meant whenever a compactification scale is reported.

The original dark-dimension argument connects the observed vacuum-energy density $\rho_\Lambda$ to a light tower of states and a compactification length of order the micron scale. Schematically, distance-type conjectures motivate a parametric relationship
\begin{equation}
 m_{\mathrm{tower}}\sim \rho_\Lambda^{\alpha},\qquad
 R\sim m_{\mathrm{tower}}^{-1},
 \label{eq:darktower}
\end{equation}
where the exponent and coefficient depend on the underlying conjecture and its realization. A much quoted benchmark is $R\sim \rho_\Lambda^{-1/4}$, which is mesoscopic in ordinary length units, together with a gravitational species scale parametrically below $\mpl$ \cite{MonteroVafaValenzuela2023,Anchordoqui2022}. The motivation does not amount to a unique value of $R$: experimental constraints, stabilization mechanisms, the light-field content, and cosmological assumptions must be included before fixing a numerical compactification radius \cite{AnchordoquiEtAl2023Lambda,LeeEtAl2020,HardyEtAl2026}.

For one extra dimension, $D=5$, the simplest relation is
\begin{equation}
 \mpl^2=M_5^3 L_5,\qquad L_5=2\pi R_5,\qquad
 M_5=\left(\frac{\mpl^2}{L_5}\right)^{1/3}.
 \label{eq:5Dmatch}
\end{equation}
\newblue{For a geometric circle radius $R_5=1\,\mu\mathrm m$, Eq.~\eqref{eq:5Dmatch} gives $M_5\simeq5.7\times10^8\,\mathrm{GeV}$ in the reduced-Planck convention used here, with $M_5\propto R_5^{-1/3}$. Quoted fundamental scales can differ with the compactification radius and the definition of the higher-dimensional Planck mass} \cite{MonteroVafaValenzuela2023,Anchordoqui2022}. The associated light KK graviton tower behaves differently from a conventional particle dark-matter sector: its existence is a consequence of compactified gravity, whereas the energy distribution and couplings depend on boundary conditions and localization. In the original 5D constructions, the location of the PBH relative to the Standard-Model brane has an especially significant effect on the visible Hawking flux \cite{Anchordoqui2024More,Anchordoqui2024Bulk}.

For two extra dimensions, $D=6$, a representative equal-radius toroidal realization satisfies
\begin{equation}
 \begin{gathered}
 \mpl^2=M_6^4(2\pi R_6)^2,\\
 M_6=\left(\frac{\mpl}{2\pi R_6}\right)^{1/2},\\
 \newblue{m_{\mathrm{KK},\min}=R_6^{-1}}.
 \end{gathered}
 \label{eq:6Dmatch}
\end{equation}
\newblue{For the two-dimensional torus, $m_{\mathrm{KK},\min}$ is the first nonzero mass; the splittings between successive higher lattice levels are not uniform.}
\revision{Two compact directions can lower the fundamental gravitational scale to the multi-TeV range when the compactification radii and the internal geometry are chosen accordingly.} A reference value $M_6\sim10\,\mathrm{TeV}$ is employed in recent \revB{6D} PBH studies \cite{Anchordoqui2025Two,LeontarisPrampromis2026Six,AhmedLeontaris2026Six}. This choice is phenomenologically interesting because, unlike the 5D species scale, it raises the prospect of microscopic black-hole production at very high-energy colliders. However, it cannot be inferred solely from the existence of the original 5D dark dimension: it relies on the two-dimensional compactification, matter localization, and consistency of the low-energy effective theory.
\revision{A further observational qualification concerns the compactification radius. For a flat torus with a geometric radius $R=1\,\mu\mathrm m$, the first nonzero gravitational KK mass is $1/R\simeq0.197\,\mathrm{eV}$ (whereas $1/(2\pi R)\simeq0.0314\,\mathrm{eV}$ is the inverse circumference, not the mass of that first torus excitation). A recent stellar-cooling analysis reports a representative bound $m_{\rm KK}\gtrsim0.6\,\mathrm{eV}$ for two extra dimensions under its assumptions \cite{HardyEtAl2026}. }\revB{A one-micron flat-torus benchmark is therefore excluded by that bound unless the KK spectrum, couplings or geometry differ from the flat-torus assumptions of Ref.~\cite{HardyEtAl2026}. We note also that the reference value $M_6\simeq10\,\mathrm{TeV}$ of Refs.~\cite{Anchordoqui2025Two,LeontarisPrampromis2026Six,AhmedLeontaris2026Six} corresponds, through Eq.~\eqref{eq:6Dmatch}, to $R\simeq0.76\,\mu$m and $m_{\rm KK}\simeq0.26\,\mathrm{eV}$, which is in the same tension. For these reasons Section~\ref{sec:cooling} introduces a cooling-compatible benchmark, $R=0.3\,\mu$m, which is used for the 6D numerical estimates quoted in the text; the curves computed at the reference radius $R=1\,\mu$m are retained as a reference for comparison with the earlier literature, and Table~\ref{tab:cooling} gives the corresponding shifts.}

\begin{figure*}[t]
 \centering

 \centering
 \includegraphics[width=\textwidth,height=.46\textheight,keepaspectratio]{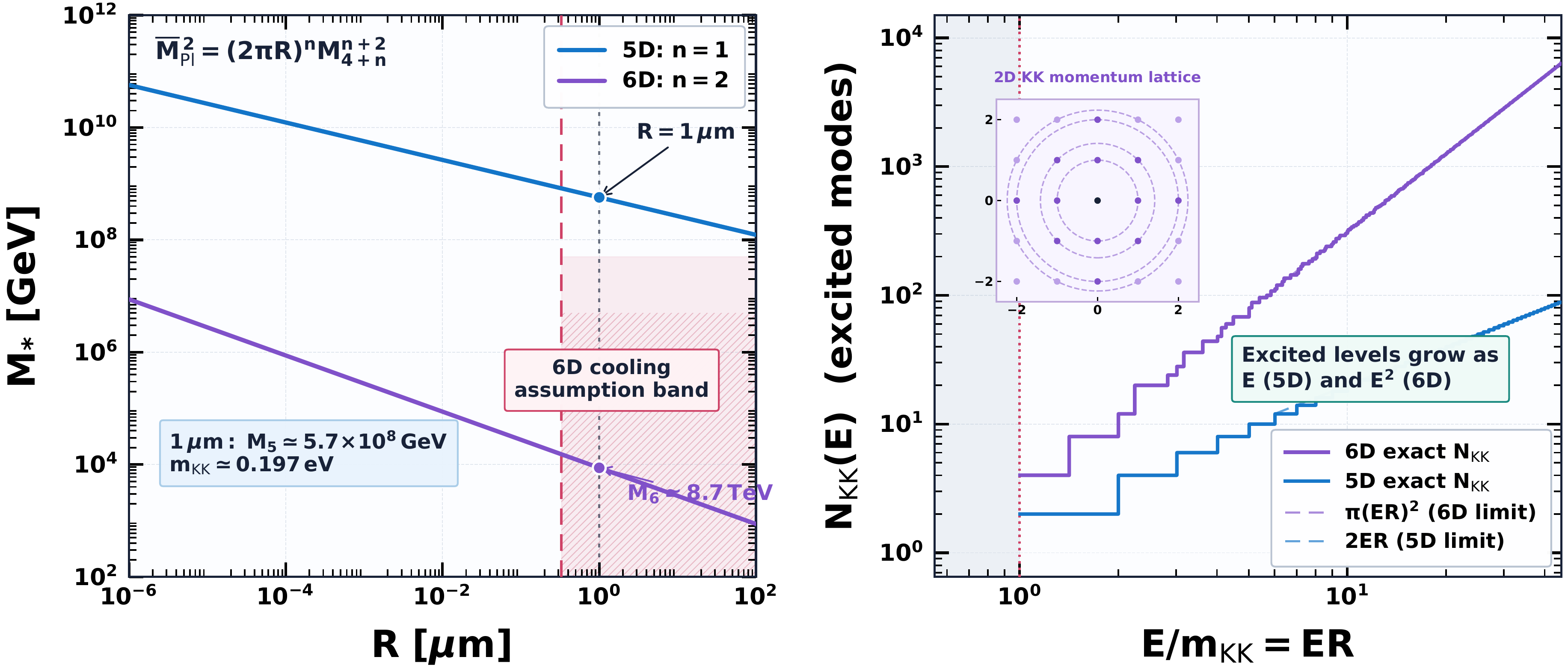}

 \caption{\revision{Compactification and KK-mode counting in representative 5D and 6D dark-dimension benchmarks. \textbf{Left:} fundamental gravitational scale inferred from the matching relation $M_{\rm Pl}^2=(2\pi R)^n M_{4+n}^{n+2}$ as a function of the compactification radius for $n=1$ and $n=2$. The markers highlight the illustrative $R=1\,\mu\mathrm m$ benchmark; for the 6D case the shaded band indicates the region most directly challenged by the stellar-cooling bound on the KK gap under the assumptions of Ref.~\cite{HardyEtAl2026}. \revB{For a flat two-torus this bound, $m_{\rm KK}\gtrsim0.6\,\mathrm{eV}$, excludes $R\gtrsim0.33\,\mu$m; the cooling-compatible benchmark $R=0.3\,\mu$m ($M_6\simeq16.0\,\mathrm{TeV}$) is discussed in Section~\ref{sec:cooling}.} \textbf{Right:} exact cumulative number of excited KK levels below an energy $E$, compared with the continuum asymptotic behaviors $N_{\rm KK}^{(5)}\simeq2ER$ and $N_{\rm KK}^{(6)}\simeq\pi(ER)^2$. The inset displays the two-dimensional momentum lattice responsible for the denser 6D tower.}}
 \label{fig:kkmodes}
\end{figure*}

\revision{The growth of the accessible KK tower is likewise informative. For one flat compact direction, the number of nonzero KK levels below a characteristic energy $E$ is exactly
\begin{equation}
 N_{\rm KK}^{(5)}(E)=\sum_{m\in\mathbb Z\setminus\{0\}}\Theta(ER-|m|)=2\lfloor ER\rfloor,
 \label{eq:kkcount5}
\end{equation}
whereas for two equal flat compact directions one has
\begin{equation}
 \begin{gathered}
 N_{\rm KK}^{(6)}(E)=\sum_{\bm m\in\mathbb Z^2\setminus\{\bm 0\}}\Theta\!\left((ER)^2-m_1^2-m_2^2\right)\\
 \simeq \pi(ER)^2 \qquad (ER\gg1).
 \end{gathered}
 \label{eq:kkcount6}
\end{equation}
The linear versus quadratic growth of the available tower helps explain why \revB{6D} dark-dimension phenomenology can depart more quickly from an effectively \revB{4D} description once the relevant physical scale exceeds the first KK gap. Figure~\ref{fig:kkmodes} summarizes both the Planck-matching relation and the KK-level growth.}

The particle sector also illustrates how higher-dimensional effects can be tested independently of black-hole observations. A bulk sterile neutrino, for example, inherits a KK spectrum from the same compact geometry, while its overlap with brane-localized leptons controls the effective \revB{4D} Yukawa couplings. A recent two-dark-dimensions construction showed that localizing the sterile-neutrino wave function can separate experimentally relevant sterile excitations from the much lighter gravitational KK scale, thereby relaxing constraints that would arise for an unlocalized flat-bulk neutrino \cite{AhmedLeontaris2026Neutrino}. Such constructions provide complementary probes of the compactification scale but do not, by themselves, fix the PBH formation spectrum or evaporation history.

\subsection{Regime of Validity of the Higher-Dimensional Description}
\label{sec:general-validity}
The relevant gravitational behavior changes with the separation scale. At $r\gg R$, the zero mode dominates and \revB{4D} gravity is recovered; at $r\ll R$, a localized bulk source probes $D$-dimensional gravity. In the weak-field regime the static potential consequently crosses schematically between
\begin{equation}
 \begin{gathered}
 V(r)\propto-\frac{G_4m_1m_2}{r}\quad(r\gg R),\\
 V(r)\propto-\frac{G_Dm_1m_2}{r^{n+1}}\quad(r\ll R).
 \end{gathered}
 \label{eq:gravitycrossover}
\end{equation}
The transition is smooth and its detailed form follows from the compact-space Green function and its KK spectrum \cite{OverduinWesson1997,ADD1999,FloratosLeontaris1999,LeeEtAl2020}. For black holes, the analogous criterion is geometric: a $D$-dimensional local solution is an appropriate first approximation when its horizon radius satisfies $\rH\ll R$, whereas large horizons are described by an effectively \revB{4D} or black-string/brane regime, with possible stability subtleties \cite{EmparanReall2008}.

An immediate consequence of these relations is that the label ``dark dimension'' does not determine a unique higher-dimensional Planck mass. A phenomenological treatment must supply the compactification manifold, its stabilized volume, the location and interactions of matter fields, the effective species cutoff, and the accessible KK spectrum. For example, a torus with radii $R_i$ has KK masses $m^2_{\boldsymbol\ell}=\sum_i \ell_i^2/R_i^2$, but a compact interval, orbifold, or curved manifold has different degeneracies and mode profiles. The crossover of gravity and the emission probabilities of black holes depend on this distinction \cite{OverduinWesson1997,MaartensKoyama2010,AnchordoquiEtAl2023Lambda}. In all numerical comparisons we explicitly assume the reduced Planck-mass convention and use the compact volume rather than identifying $R$ and $2\pi R$ interchangeably.

The effective description also has an upper limit of validity. In a gravitational effective field theory the curvatures and relevant physical energies should lie below the applicable higher-dimensional cutoff, which need not coincide with the classical compactification scale. The criterion $r_H\ll R$ determines whether the local black-hole geometry is approximately higher dimensional; it does not independently establish that the cosmological formation epoch is semiclassical. Conversely, for $r_H\gtrsim R$ the black hole need not evolve smoothly into a naive \revB{4D} Schwarzschild solution. Horizon topology, binding to a brane, and black-string stability can become relevant \cite{EmparanReall2008,FriedlanderEtAl2022}. These qualifications will be important in evaluating proposed sub-gram PBH populations in TeV-scale 6D gravity.

\subsection{Astrophysical Bounds on the Compactification Radius}
\label{sec:cooling}
\begin{revBblock}
Energy loss into KK gravitons provides the most important astrophysical constraint on the 6D realization. The emission rate from a stellar plasma of temperature $T$ is proportional to the number of KK levels that are kinematically accessible, $N_{\rm KK}(T)\propto(TR)^n$ (Eqs.~\eqref{eq:kkcount5}--\eqref{eq:kkcount6}), divided by $M_{\rm Pl}^2$; for $n=2$ it therefore grows quadratically with $TR$, compared with linearly for $n=1$. For a supernova core with $T\approx30\,\mathrm{MeV}$ and $R=1\,\mu$m, $TR\approx1.5\times10^{8}$, so a 6D flat torus opens $\sim7\times10^{16}$ accessible levels against $\sim3\times10^{8}$ in 5D. This is why stellar energy-loss arguments are innocuous for a single micron-sized dimension but decisive for two. For SN~1987A, Cullen and Perelstein obtained $M_6>50\,\mathrm{TeV}$, corresponding to $R<0.3\,\mu$m in their conventions~\cite{CullenPerelstein1999}, and subsequent analyses refined the nucleon--nucleon bremsstrahlung rate that controls the emission~\cite{BargerEtAl1999,HanhartEtAl2001}. The recent re-analysis of Ref.~\cite{HardyEtAl2026}, which includes resonant photon mixing and pion-induced production, finds $m_{\rm KK}=1/R\gtrsim0.6\,\mathrm{eV}$, i.e., $R\lesssim0.33\,\mu$m, for a flat two-torus. Limits that rely on the photons from KK-graviton decays, either in the diffuse gamma-ray background produced by all past supernovae or through the heating of neutron stars by trapped KK gravitons, are much stronger~\cite{HannestadRaffelt2001,HannestadRaffelt2002,HannestadRaffelt2003}, but they do not apply if the KK gravitons decay dominantly into lighter KK states through KK-number violation~\cite{HardyEtAl2026,Anchordoqui2025Two}, which is why Ref.~\cite{Anchordoqui2025Two} requires that the two micron-scale dimensions admit no isometries. The cooling bound itself does not rely on the decay channel.

We therefore adopt $R=0.3\,\mu$m ($m_{\rm KK}\simeq0.66\,\mathrm{eV}$, $M_6\simeq16.0\,\mathrm{TeV}$ from Eq.~\eqref{eq:6Dmatch}) as the cooling-compatible 6D benchmark for the numerical estimates in this review, and keep $R=1\,\mu$m as a reference to facilitate comparison with Refs.~\cite{Anchordoqui2025Two,LeontarisPrampromis2026Six,AhmedLeontaris2026Six}. This benchmark satisfies the bound of Ref.~\cite{HardyEtAl2026} and lies at the edge of the SN~1987A bound of Ref.~\cite{CullenPerelstein1999}. Table~\ref{tab:cooling} shows how the 6D quantities used below scale with $R$. The SIGW mass--frequency relation, Eqs.~\eqref{eq:massk}--\eqref{eq:massfreq}, is independent of $R$; only the position of the KK threshold and of the regime boundaries moves, by factors of order two to three, so that the reference-radius curves remain qualitatively representative.
\end{revBblock}

\begin{table*}[t]
\centering
\caption{\revB{Dependence of the 6D benchmark quantities on the compactification radius of a flat two-torus (reduced-Planck convention, $\gamma=0.2$). The $R=0.3\,\mu$m column is consistent with the stellar-cooling bound $m_{\rm KK}\gtrsim0.6\,\mathrm{eV}$ of Ref.~\cite{HardyEtAl2026}.}}
\label{tab:cooling}

\centering
\color{black}\small
\setlength{\tabcolsep}{4pt}%
\renewcommand{\arraystretch}{1.10}%
\begin{tabular}{@{}p{0.40\linewidth}ccc@{}}
\toprule
\textbf{Quantity} & \shortstack[c]{$\bm{R=1\,\mu}$\textbf{m}\\\textbf{(reference)}} & \shortstack[c]{$\bm{R=0.3\,\mu}$\textbf{m}\\\textbf{(benchmark)}} & \textbf{Scaling} \\
\midrule
$m_{\rm KK}=1/R$ & $0.197$\,eV & $0.66$\,eV & $R^{-1}$ \\
$M_6$, Eq.~\eqref{eq:6Dmatch} & $8.7$\,TeV & $16.0$\,TeV & $R^{-1/2}$ \\
Lower mass from $H_f<M_6$, Eq.~\eqref{eq:formationcutoff} & $3.1\times10^{9}$\,g & $1.7\times10^{9}$\,g & $M_6^{-1}\propto R^{1/2}$ \\
$M_{\rm cross}=\tfrac43M_{\rm Pl}^2R$, Eq.~\eqref{eq:crossmass} & $7\times10^{22}$\,g & $2\times10^{22}$\,g & $R$ \\
Mass with $H_f=1/R$, $4\pi\gamma M_{\rm Pl}^2R$ & $1.4\times10^{23}$\,g & $4\times10^{22}$\,g & $R$ \\
Peak SIGW frequency at $H_f=1/R$, Eq.~\eqref{eq:massfreq} & $3\times10^{-4}$\,Hz & $5.5\times10^{-4}$\,Hz & $R^{-1/2}$ \\
$T_H$ at fixed $M$ (6D) & $1$ & $\times\,2.2$ & $M_6^{4/3}$ \\
\bottomrule
\end{tabular}

\end{table*}

%=======================================================================
\section{Higher-Dimensional Black Holes and Their Thermodynamics}
\label{sec:bh}
%=======================================================================
The natural reference geometry is the static, asymptotically flat Schwarzschild--Tangherlini solution in $D$ spacetime dimensions\revA{~\cite{Tangherlini1963}}. In an uncompactified local patch the line element is
\begin{equation}
 \begin{gathered}
 ds^2=-F_D(r)dt^2+F_D(r)^{-1}dr^2+r^2d\Omega_{D-2}^2,\\
 F_D(r)=1-\left(\frac{\rH}{r}\right)^{D-3}.
 \end{gathered}
 \label{eq:tang}
\end{equation}
The area of a unit $(D-2)$-sphere and the horizon--mass relation are
\begin{equation}
 \Omega_{D-2}=\frac{2\pi^{(D-1)/2}}{\Gamma[(D-1)/2]},\qquad
 \rH^{D-3}=\frac{16\pi G_DM}{(D-2)\Omega_{D-2}}.
 \label{eq:horizon}
\end{equation}
Using the reduced scale defined in Eq.~\eqref{eq:newton}, the horizon can equivalently be expressed as
\begin{equation}
 \rH=\left[\frac{2M}{(D-2)\Omega_{D-2}M_D^{D-2}}\right]^{1/(D-3)}.
 \label{eq:horizonMD}
\end{equation}
The corresponding temperature, area entropy, and first law are
\begin{equation}
 T_H=\frac{D-3}{4\pi\rH},\qquad
 S_D=\frac{\Omega_{D-2}\rH^{D-2}}{4G_D},\qquad
 dM=T_H\,dS_D,
 \label{eq:thermo}
\end{equation}
where the last relation assumes a non-rotating, uncharged, noncosmological solution. It immediately follows that
\begin{equation}
 \begin{gathered}
 \rH\propto M^{1/(D-3)},\qquad
 T_H\propto M^{-1/(D-3)},\\
 S_D\propto M^{(D-2)/(D-3)}.
 \end{gathered}
 \label{eq:scalings}
\end{equation}
These exponents are universal within the assumptions of Einstein gravity and a small, localized, asymptotically flat black hole; the prefactors remain convention- and geometry-dependent \cite{Tangherlini1963,Bekenstein1973,Hawking1975,EmparanReall2008,Kanti2004}.

For $D=5$, we have $\Omega_3=2\pi^2$, thus formulae (\ref{eq:horizonMD}) and (\ref{eq:thermo}) give
\begin{equation}
 \begin{gathered}
 \rH^{(5)}=\left(\frac{8G_5M}{3\pi}\right)^{1/2},\\
 T_H^{(5)}=\frac{1}{2\pi\rH^{(5)}},\\
 S_5=\frac{\pi^2(\rH^{(5)})^3}{2G_5}.
 \end{gathered}
 \label{eq:5Dthermo}
\end{equation}
For $D=6$, we have  $\Omega_4=8\pi^2/3$, and hence
\begin{equation}
 \begin{gathered}
 \rH^{(6)}=\left(\frac{3G_6M}{2\pi}\right)^{1/3},\\
 T_H^{(6)}=\frac{3}{4\pi\rH^{(6)}},\\
 S_6=\frac{2\pi^2(\rH^{(6)})^4}{3G_6}.
 \end{gathered}
 \label{eq:6Dthermo}
\end{equation}
At a fixed numerical mass, temperatures should not be compared without fixing the fundamental scales and compactification conventions in each dimensional realization. Since the leading exponents provide a useful compact reference, they are summarized in \revB{Table~\ref{tab:scalings}.}
\begin{table*}[t]
\centering
\caption{\revB{Leading mass dependence of the horizon radius $r_H$, Hawking temperature $T_H$, entropy $S_D$, mass-loss rate $|\dot M|$ and lifetime $\tau$ for small, non-rotating, neutral black holes in $D=4,5,6$ without memory burden ($p=0$), assuming a constant number of radiated degrees of freedom.}}
\label{tab:scalings}
\color{black}
\setlength{\tabcolsep}{4pt}%
\renewcommand{\arraystretch}{1.10}%
\begin{tabular}{cccccc}
\toprule
$D$ & $r_H$ & $T_H$ & $S_D$ & $|\dot M|_{p=0}$ & $\tau_{p=0}$\\
\midrule
4 & $M$ & $M^{-1}$ & $M^2$ & $M^{-2}$ & $M^3$\\
5 & $M^{1/2}$ & $M^{-1/2}$ & $M^{3/2}$ & $M^{-1}$ & $M^2$\\
6 & $M^{1/3}$ & $M^{-1/3}$ & $M^{4/3}$ & $M^{-2/3}$ & $M^{5/3}$\\
\bottomrule
\end{tabular}
\end{table*}
These powers follow from localized, approximately asymptotically flat Einstein black holes with effectively constant radiating degrees of freedom. Thresholds for new particle species, KK emission, changing greybody factors, black-hole rotation, or compactification transitions can all modify the coefficients and make the total lifetime deviate from a single power law. In particular, a multiplicative suppression of entropy  should not be introduced by changing only an exponent of $M$ in an otherwise unchanged integrated evaporation history.
 It is worth noting here that a low $M_6$ and high $M_5$ scales correspond to physically different theories, with different physics implications and putative experimental signatures.

\begin{figure*}[t]

 \centering
 \includegraphics[width=\textwidth,height=.50\textheight,keepaspectratio]{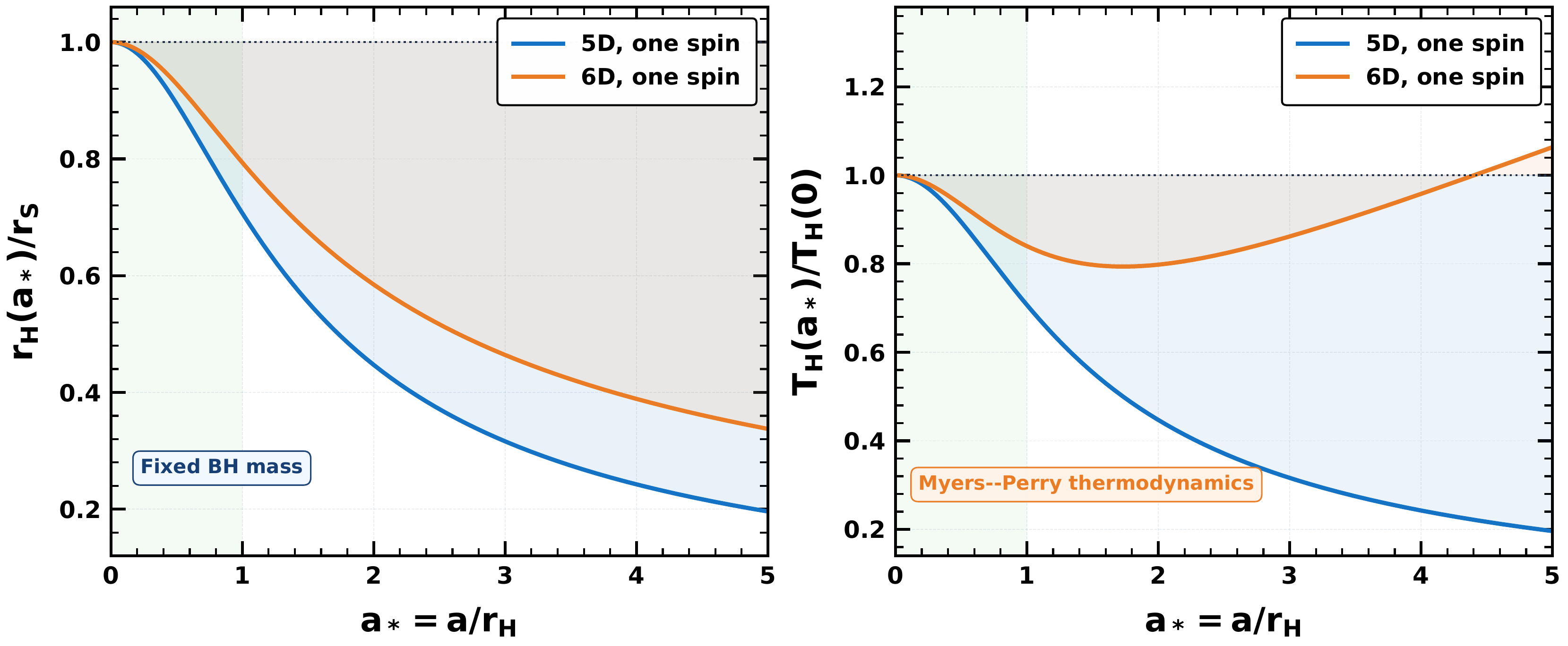}

 \caption{Linked geometric and thermodynamic diagnostics for higher-dimensional black holes. \textbf{Upper panels:} mass dependence of the dimensionless horizon-to-compactification ratios and the Hawking temperatures in illustrative 5D and 6D constructions. A localized higher-dimensional description is appropriate on the $r_H/R\ll1$ side of a geometric transition, independently of any cosmological formation assumption. \textbf{Lower panels:} effect of a dimensionless single-plane spin parameter on the horizon radius and the Hawking temperature at fixed black-hole mass for the 5D and 6D Myers--Perry families. The normalized curves show instantaneous thermodynamics; % \emph{not} dynamical spin-down trajectories; 
 absolute temperatures depend on the separate fundamental scales and conventions used in the two constructions.}
 \label{fig:thermo}
\end{figure*}

The upper pair of panels in Fig.~\ref{fig:thermo} displays this geometric and thermal comparison, while its lower pair makes the separate influence of a single-plane spin explicit. Stacking the two related diagnostics shows the distinction between varying the black-hole mass at fixed compactification and varying angular momentum at fixed mass. Neither curve determines a complete evaporation trajectory without spin-dependent greybody emission rates.

Rotation changes the thermodynamics and the emitted spectra. In the Myers--Perry family a stationary horizon admits one or more independent angular momenta, and the mass, horizon location, surface gravity, and angular velocity become functions of the rotation parameters \cite{MyersPerry1986,EmparanReall2008}. For a single rotating plane, the schematic horizon condition may be written as
\begin{equation}
 \rH^{D-5}(\rH^2+a^2)=\mu_D,
 \label{eq:rotH}
\end{equation}
where $a$ is the rotation parameter and $\mu_D$ is related to the Arnowitt\revB{--}Deser\revB{--}Misner mass in the specified convention. The temperature is obtained from the surface gravity, and the first law becomes
\begin{equation}
 dM=T_HdS_D+\Omega_H dJ
 \label{eq:firstrot}
\end{equation}
for a singly spinning neutral solution. Here  $T_H$ and $\Omega_H$ are the Hawking temperature and horizon angular velocity, conjugate to the entropy $S_D$ and angular momentum $J$, respectively.

Angular momentum is radiated through spin-dependent greybody factors; an evaporating rotating hole generally undergoes spin-down and mass loss rather than evolving along a static Schwarzschild sequence. The evaporation can be anisotropic, and the relative importance of brane-localized fields and bulk gravitons changes with the dimension and spin \cite{IdaOdaPark2003,IdaOdaPark2005,CardosoEtAl2006,CasalsEtAl2007}.

For electrically charged configurations the first law also contains an electrostatic term $\Phi_HdQ$. Near an extremal limit, a black hole can exhibit a suppressed temperature and a parametrically enhanced lifetime. The effective lifetime enhancement, often encoded using a small positive parameter $\beta$ measuring departure from extremality, depends on which charge is conserved, which charged species can be emitted, and whether the limiting configuration remains semiclassically well defined. A lifetime factor such as $\tau_{\rm near-ext}/\tau_{\rm ref}\propto\beta^{-1/2}$ has been employed in specified \revB{6D} constructions, however,  it is not a universal prediction for every charged black hole \cite{Anchordoqui2024Extremal,LeontarisPrampromis2026Six}. Gauge discharge and Schwinger pair production may strongly limit the persistence of a near-extremal population \cite{MonteroEtAl2020FL}.

The instantaneous Hawking flux is more accurately expressed as a sum over field species, spins, and angular modes,
\begin{equation}
 \frac{d^2 E}{d\omega\,dt}=\sum_{i,\ell,m}\frac{N_i}{2\pi}
 \frac{\omega\,\Gamma_{i\ell m}(\omega;D,J,Q)}
 {\exp\!\left[(\omega-m\Omega_H-q_i\Phi_H)/T_H\right]-(-1)^{2s_i}},
 \label{eq:greybody}
\end{equation}
where $\Gamma_{i\ell m}$ denotes the appropriate greybody transmission probability and $N_i$ summarizes internal degeneracies. The expression is schematic when several rotation planes are present, thus, their angular velocities must then appear independently. It also makes clear why black-hole lifetimes cannot be read off from temperature alone. The correct radiated power is a weighted integral over the available states and depends on which fields inhabit the brane or the bulk \cite{EmparanHorowitzMyers2000,KantiMarchRussell2002,Kanti2004,IdaOdaPark2003}.

For a small, non-rotating, neutral black hole, dimensional analysis provides a useful baseline
\begin{equation}
 \begin{gathered}
 \frac{dM}{dt}=-\alpha_D M^{-2/(D-3)},\\
 \tau_0(M_i)=\frac{D-3}{D-1}\frac{M_i^{(D-1)/(D-3)}}{\alpha_D},
 \end{gathered}
 \label{eq:stdloss}
\end{equation}
where $\alpha_D>0$ absorbs the gravitational scale, greybody factors, and the available emission channels, and the displayed lifetime neglects the final trans-Planckian phase. Consequently,
\begin{equation}
 \begin{gathered}
 \tau_0\propto M_i^3\ (D=4),\\
 \tau_0\propto M_i^2\ (D=5),\\
 \tau_0\propto M_i^{5/3}\ (D=6).
 \end{gathered}
 \label{eq:standardpowers}
\end{equation}
One should not extrapolate this small-hole formula beyond the crossover $\rH\sim R$ or into a strongly quantum region where $S_D$ is no longer large. In addition, the survival time $\tau_0>t_0$ is a necessary condition for PBH dark matter, but it does not by itself ensure that Hawking radiation, mass accretion, mergers, or the abundance distribution satisfy all observations.

%=======================================================================
\section{The Quantum Memory-Burden Effect and Evaporation History}
\label{sec:memory}
%=======================================================================

The semiclassical evaporation law provides the baseline against which any proposed quantum modification must be assessed. We distinguish the microscopic motivation for memory burden from its phenomenological parametrization and consider how the resulting evaporation histories are constrained by observations.

\subsection{Status and Assumptions of the Memory-Burden Effect}
\label{sec:mb-status}
\revision{Hawking's leading calculation gives an approximately thermal spectrum for a slowly evolving black hole, but its semiclassical approximation does not determine the full quantum state or settle the black-hole information problem. In particular, thermality at leading order is not a proof that information is destroyed. Memory-burden models explore a more specific possibility: occupation of information-carrying degrees of freedom can make further depletion energetically costly and thereby suppress the late emission rate \cite{DvaliGomez2013,DvaliEtAl2020,DvaliEtAl2024}. The effect may prolong the lifetime of an initially light PBH, but neither a universal suppression exponent nor a permanent remnant follows without additional dynamical assumptions \cite{AlexandreEtAl2024,KohriTeradaYanagida2025,Dvali:2025ktz}. For phenomenology, the onset and normalization of the burden are therefore inputs to be tested, not consequences of semiclassical thermodynamics.}

\revB{We stress that the memory-burden effect is a hypothesis, not established physics. It has been derived and simulated in prototype many-body systems with enhanced memory capacity~\cite{Dvali:2018xpy,DvaliEtAl2020}, and an analogous back-reaction has been exhibited in solitonic field-theory systems~\cite{DvaliEtAl2024}, but it has not been derived for black holes from first principles, either in semiclassical gravity or in a complete theory of quantum gravity. Its application to black holes rests on four assumptions: (A1) a black hole is a critical system whose Bekenstein--Hawking entropy $S$ counts nearly gapless memory modes, as in the quantum $N$-portrait~\cite{DvaliGomez2013}; (A2) the information stored in these modes is released much more slowly than the black hole loses mass, so that the memory pattern becomes energetically costly as the master mode depletes; (A3) the resulting back-reaction becomes significant after a sizable fraction of the mass has been radiated, usually taken at the half-decay point ($q\approx1/2$)~\cite{DvaliEtAl2020,AlexandreEtAl2024,ThossBurkertKohri2024}; and (A4) the subsequent emission rate is suppressed by a power of the entropy, $\Gamma\propto S^{-p}$. None of these is a consequence of Hawking's semiclassical calculation, and the onset, the duration of the transition~\cite{Dvali:2025ktz} and the index $p$ are at present free inputs. In particular, the prototype Hamiltonian~\eqref{eq:hamiltonian} motivates integer values $p=1,2$, but the identification of its mode-gap exponent with the phenomenological evaporation index is an additional modelling assumption. Throughout this review, results that depend on (A1)--(A4) are therefore presented as conditional on a speculative framework.}

\subsection{Microscopic Model and Two-Stage Parametrization}
\label{sec:mb-model}

\revision{A simple many-body Hamiltonian illustrates the mechanism without presupposing a unique black-hole evaporation history \cite{Dvali:2018xpy,Dvali:2025ktz}:}  
\begin{equation}
 \begin{gathered}
 \hat{\mathcal H}=\varepsilon_0\hat n_0+
 \varepsilon_K\left(1-\frac{\hat n_0}{N_c}\right)^p
 \sum_{k=1}^{K}\hat n_k ,\\
 \hat n_k=\hat a_k^\dagger\hat a_k,\\
 [\hat a_i,\hat a_j^\dagger]=\delta_{ij}.
 \end{gathered}
 \label{eq:hamiltonian}
\end{equation}
Memory modes become gapless at critical master-mode
occupation $n_0=N_c$. Subsequent depletion raises the energy cost
of a retained memory pattern, generating a backreaction that
opposes further decay. In the proposed black-hole correspondence,
$\varepsilon_0=r_S^{-1}$, $N_c=K=S$, $N_m\equiv\sum_k n_k=S/2$,
and $\varepsilon_K=\sqrt{S}/r_S$, where $S$ and $r_S$ refer to
the initial black hole. For $p>1$, the critical fractional mass
loss scales as
\begin{equation}
 \epsilon_{\rm loss}\equiv\frac{\Delta M_{\rm crit}}{M_0}
 \sim\left(p\sqrt{S}\right)^{-1/(p-1)}.
\end{equation}
\revision{In this microscopic example, $p=2$ corresponds to a small fractional depletion $\epsilon_{\rm loss}\sim S^{-1/2}$, whereas larger $p$ can postpone significant backreaction. Here $p$ describes the mode-gap Hamiltonian; identifying it with the phenomenological evaporation index below is an additional modelling assumption. We also distinguish $\epsilon_{\rm loss}$ from the remaining-mass fraction $q$ used in the two-stage lifetime ansatz.}

\revision{For cosmological applications, we use a two-stage parametrization as a benchmark rather than a microscopic prediction.}
It assumes ordinary evaporation until the mass reaches a fraction $q$ of its initial value $M_i$, with $0<q<1$. 
The subsequent evolution is described by
\begin{equation}
 \frac{dM}{dt}=\begin{cases}
 -\alpha_D M^{-2/(D-3)}, & M>qM_i,\\[0.3em]
 -\alpha_D M^{-2/(D-3)}\left[\dfrac{S_D(M)}{S_{\rm ref}}\right]^{-p}, & M\leq qM_i.
 \end{cases}
 \label{eq:memoryansatz}
\end{equation}
\revB{We fix the normalization by adopting $S_{\rm ref}=1$, i.e., the entropy in Eq.~\eqref{eq:memoryansatz} is the dimensionless Bekenstein--Hawking entropy (in units of $k_B$), so that the burdened rate is the Hawking rate multiplied by $S_D(M)^{-p}$. This is the convention of Refs.~\cite{AlexandreEtAl2024,ThossBurkertKohri2024,MontefalconeEtAl2026}, where $p$ is usually denoted $k$, and it makes $\mathcal Q_L=S_D(M)^{-p}$ in Eq.~\eqref{eq:enhancement}. Because $S_D\gg1$ for any semiclassical black hole, the step at $M=qM_i$ represents an abrupt transition; a finite transition duration~\cite{Dvali:2025ktz} can be included through the function $\mathcal Q(t)$ introduced below. An alternative convention, used in part of the literature, evaluates the entropy at formation, $|\dot M|\propto M^{-b_D}S_D(M_i)^{-p}$; it yields the same initial-mass exponent for fixed $q$ but a different time profile and therefore different prompt and late-time particle yields (see below). All lifetime curves in Fig.~\ref{fig:overview} use $S_{\rm ref}=1$, and when results from the literature are quoted we state which convention they use.} The memory index $p\geq0$ measures the strength of the assumed suppression, and $p=0$ returns standard Hawking loss. 

Next, we return to Eq.~\eqref{eq:scalings}, and using $S_D(M)\propto M^{(D-2)/(D-3)}$, 
we find that the late-time rate takes the parametric form
\begin{equation}
 \left|\frac{dM}{dt}\right|_{\rm MB}\propto
 M^{-[2+p(D-2)]/(D-3)}.
 \label{eq:memoryrate}
\end{equation}
The corresponding integrated duration between two masses in the suppressed phase obeys
\begin{equation}
 \begin{gathered}
 \Delta t_{\rm MB}\propto
 \frac{M_{\rm start}^{\nu_D(p)}-M_{\rm end}^{\nu_D(p)}}{\nu_D(p)},\\
 \nu_D(p)=\frac{D-1+p(D-2)}{D-3},
 \end{gathered}
 \label{eq:memorypower}
\end{equation}
when $S_{\rm ref}$ is independent of the initial mass and the coefficient of the evaporation law is held fixed. \revision{For $M_{\rm start}=qM_i$ and a negligible endpoint mass, the nominal scaling is $\tau_{\rm MB}\propto M_i^{\nu_D(p)}$ only when $q$, $S_{\rm ref}$, and the radiative coefficient are held fixed as the initial mass is varied.} If the reference entropy itself scales with $M_i$, the mass-power counting must be repeated. This point is relevant when comparing formulas originating in different memory-burden conventions.

For $D=5$ and $D=6$, the baseline and modified exponents \revB{are listed in Table~\ref{tab:powers}.}
\begin{table}[!htbp]
\centering
\caption{\revB{Exponent $\nu_D(p)$ of the initial-mass dependence of the lifetime, $\tau\propto M_i^{\nu_D(p)}$, for the two-stage memory-burden parametrization with fixed $q$ and $S_{\rm ref}$.}}
\label{tab:powers}
\color{black}
\setlength{\tabcolsep}{4pt}%
\renewcommand{\arraystretch}{1.10}%
\begin{tabular}{cccc}
\toprule
 & $p=0$ & $p=1$ & $p=2$\\
\midrule
$D=5$ & $2$ & $7/2$ & $5$\\
$D=6$ & $5/3$ & $3$ & $13/3$\\
\bottomrule
\end{tabular}
\end{table}
The different exponents show that a given phenomenological suppression need not influence 5D and 6D PBHs in the same way. In particular, a $p=2$ memory burden produces a fifth power of the initial mass in the 5D approximation but a $13/3$ power in the 6D approximation. The \revB{6D} result agrees with the stated non-extremal parameterization of Ref.~\cite{AhmedLeontaris2026Six}; charged near-extremal solutions require additional factors and potentially different decay stages.

For clarity, the two-stage Ansatz can be integrated without dropping the transition mass. Let $b_D=2/(D-3)$, $a_D=(D-2)/(D-3)$, and write the entropy as $S_D=s_D M^{a_D}$ over the regime where the higher-dimensional local geometry applies. If $S_{\rm ref}$ is a fixed, mass-independent constant, the durations of the unmodified and memory-burden phases are
\begin{align}
 t_{\rm pre}(M_i,q)&=\frac{M_i^{1+b_D}-(qM_i)^{1+b_D}}{\alpha_D(1+b_D)},\\
 t_{\rm MB}(M_i,q,M_f)&=\frac{(s_D/S_{\rm ref})^p}{\alpha_D[1+b_D+p a_D]}
 \notag\\ &\quad\left[(qM_i)^{1+b_D+p a_D}-M_f^{1+b_D+p a_D}\right].
 \label{eq:memoryintegrated}
\end{align}
Thus the total duration is $t_{\rm pre}+t_{\rm MB}$; the threshold at which the second term dominates depends on the normalization and on $q$, not merely on $p$. A different, commonly used prescription freezes the suppression factor at a characteristic initial or transition entropy, $|\dot M|\propto M^{-b_D} S_D(M_i)^{-p}$. It can reproduce the same initial-mass exponent if $q$ is held fixed, but gives a different time profile and hence different prompt and late-time particle yields. One must therefore specify whether the entropy in the rate is evaluated at the instantaneous mass, at the onset, or at formation. Importantly, the ratio $[S_D(M)/S_D(qM_i)]^{-p}$ by itself grows as $M$ decreases and is \emph{not} a suppression below the transition point; an additional small prefactor would be required in that normalized convention.

A smooth transition may be parameterized by a positive function $\mathcal Q(t)$ multiplying the standard luminosity rather than by a sharp step. Its observational effect depends on the time distribution $dE_{\rm visible}/dt$, which is not determined by the final survival time. Recent studies find materially different constraints on ultralight PBHs depending on how abrupt the transition is; some analyses retain narrow light-mass windows, while others show that a continuous residual flux is strongly constrained by BBN and recombination \cite{MontefalconeEtAl2026,ChaudhuriKohriThoss2025,DondariniEtAl2025}. 

% The separate lifetime figure is intentionally omitted; the left panel of Fig.~\ref{fig:overview} retains it.

For a more direct comparison, one can define the lifetime enhancement factor and instantaneous luminosity ratio,
\begin{equation}
 \begin{gathered}
 \mathcal E_\tau(M_i;p)\equiv\frac{\tau_{\rm MB}(M_i;p)}{\tau_0(M_i)},\\
 \mathcal Q_L(M;p)\equiv \frac{L_{\rm MB}(M)}{L_0(M)}
 =\left[\frac{S_D(M)}{S_{\rm ref}}\right]^{-p}.
 \end{gathered}
 \label{eq:enhancement}
\end{equation}
\revision{The lifetime curves in the left panel of Fig.~\ref{fig:overview} visualize the distinct mass dependences, while the formulas above show their dependence on the chosen entropy normalization.} A large $\mathcal E_\tau$ does not automatically make a low-mass PBH cosmologically viable. During the early, unsuppressed stage a substantial fraction $1-q$ of the initial mass has already been emitted. That energy can alter primordial light-element abundances, heat or ionize the cosmic gas, or generate high-energy photons and leptons whose spectra are constrained by observations \cite{CarrEtAl2010,CarrEtAl2021,AcharyaKhatri2020,KorwarProfumo2023}. \revC{The sensitivity of BBN to PBH evaporation was first demonstrated by Zeldovich, Starobinsky, Khlopov, and Chechetkin~\cite{Zeldovich1977}, who showed that nucleons and antinucleons emitted by evaporating black holes with masses of roughly $10^{9}$--$10^{12}$\,g modify the primordial helium and deuterium abundances, and thereby derived strong limits on the PBH spectrum in that mass range; the development of these BBN constraints is reviewed in Ref.~\cite{Khlopov2010}, and modern treatments that include hadronic injection and updated nuclear-reaction networks are given in Refs.~\cite{KohriYokoyama2000,KeithEtAl2020}. Since this is precisely the epoch in which the pre-burden emission of light memory-burdened PBHs is released, the same physical argument applies to the first stage of Eq.~\eqref{eq:memoryansatz} (see Section~\ref{sec:gamma}).} The relevant constraint depends on the initial mass function, PBH abundance, evaporation history, and location relative to the Standard-Model brane.

\noindent\textbf{Rotating black holes and memory suppression.}
 A rotating black hole may lose angular momentum rapidly in the first evaporation stage. A sufficiently near-extremal charged black hole, in particular,  can have a much lower Hawking temperature, but whether it remains highly charged depends on the availability of light charged states and pair production. The two mechanisms do not generally commute and a prescribed $S_D^{-p}$ suppression may change both mass and angular-momentum loss, whereas near-extremality changes the thermodynamics and the particle spectrum already in the ordinary semiclassical regime \cite{LeontarisPrampromis2026Five,LeontarisPrampromis2026Six,Anchordoqui2024Extremal}. A reliable population calculation must evolve $M(t)$, $J(t)$, and $Q(t)$ consistently where the conserved quantities are relevant.

An instructive tension in the existing literature concerns the extrapolation from enhanced lifetimes to enlarged all-dark-matter mass windows. Anchordoqui, Antoniadis, and L\"ust re-evaluated gamma-ray constraints in the brane-localized 5D setting and concluded that speculative memory-burden corrections do not alter their stated gamma-ray-constrained \revB{all-dark-matter} interval \cite{Anchordoqui2024More}. Other studies find much lower survival thresholds in rotating, bulk, and \revB{6D} frameworks, with important dependence on emission channels and the assumed $p=2$ late-time suppression \cite{Anchordoqui2024Bulk,LeontarisPrampromis2026Five,LeontarisPrampromis2026Six,AhmedLeontaris2026Five,AhmedLeontaris2026Six}. These claims are not necessarily inconsistent because the setups and constraints are different. The useful review question is therefore not simply whether memory burden makes black holes live longer, but which observables constrain their \emph{entire} history, including the portion before any hypothetical suppression sets in.

For a population with differential number density $dn_i/dM_i$, the deposited energy per unit physical volume may be written schematically as
\begin{equation}
 \begin{gathered}
 \left.\frac{d\rho_{\rm dep}}{dt}\right|_{z}=
 \int dM_i\,\frac{dn_i(z)}{dM_i}
 \\ \qquad\sum_X\int dE\, f_{{\rm dep},X}(z,E)\,
 \left.\frac{d^2E_X}{dE\,dt}\right|_{M_i,z},
 \end{gathered}
 \label{eq:deposition}
\end{equation}
\newblue{where the energy integral weights the differential power emitted in each species by its deposition efficiency at redshift $z$. The efficiency generally depends on the subsequent transport and interactions of the emitted particles.} 
Here $M_i$ is the initial PBH mass, $dn_i(z)/dM_i$ is the physical number density per unit initial mass at redshift $z$, $X$ labels
the emitted particle species, \newblue{$d^2E_X/(dE\,dt)$ is the differential energy spectrum emitted per unit time by an individual PBH in species $X$}, and $f_{{\rm dep},X}(z,E)$ is
the fraction of the energy emitted at energy $E$ that is deposited in the cosmological medium.

The expression emphasizes that the mass lost before the onset of memory burden cannot be ignored simply because the final black hole is long lived. The precise form of $f_{{\rm dep},X}$ is channel dependent and differs for particles confined to the brane and those lost into a dark bulk. Gamma-ray observations constrain present-day visible luminosity; BBN probes earlier injection and expansion; CMB anisotropies and distortions probe different epochs and spectral energy releases; high-energy photons, neutrinos, and cosmic rays may constrain later emission \cite{Chianese2025Gamma,TanZhou2026,AmbrosoneEtAl2026,ChaudhuriKohriThoss2025,DondariniEtAl2025,CarrIovinoEtAl2026}.

A useful bookkeeping distinction is between (i) the birth mass $M_i$, (ii) the mass $M(z)$ during emission, and (iii) the surviving mass $M_0$. Standard monochromatic limits often assume these are approximately equal over the relevant period, an assumption that can fail badly for evaporating or burdened low-mass populations. The difference becomes acute when one assumes a large late-time abundance but has not accounted for the energy radiated by its progenitors. Brane-to-bulk escape provides another possible change in visibility, yet even then the invisible energy flow has cosmological consequences.

\subsection{Memory Burden versus Gamma-Ray Limits in Five Dimensions}
\label{sec:gamma}
\begin{revBblock}
A longer lifetime does not by itself make a 5D PBH population an acceptable dark-matter candidate, because a burdened black hole keeps radiating, at a reduced rate, and both the epoch and the energy band of this radiation differ from the 4D case. The decisive point, emphasized in Ref.~\cite{Anchordoqui2024More}, is the temperature--mass relation. In 4D, the memory-burden window $10^{9}\lesssim M/\mathrm{g}\lesssim10^{10}$ corresponds to present-day temperatures $T_H\sim1$--$10\,\mathrm{TeV}$, a band where diffuse gamma-ray limits are comparatively weak and which is now probed by LHAASO and by ultra-high-energy cosmic rays~\cite{Chianese2025Gamma,TanZhou2026,AmbrosoneEtAl2026}. In 5D, $T_H\propto M^{-1/2}$ (Eq.~\eqref{eq:5Dthermo}); with the conventions of Ref.~\cite{Anchordoqui2024More}, $T_H\sim(M/10^{12}\,\mathrm{g})^{-1/2}\,\mathrm{MeV}$. TeV temperatures are then reached only for $M\sim10^{-2}$--$1$\,g, below the mass required to survive to the present for $p=1$ ($M\gtrsim5$\,g in the same conventions), whereas the 5D black holes that do survive radiate today at sub-TeV energies: from a few hundred GeV for the lightest survivors down to the MeV and keV ranges for $M\gtrsim10^{12}$\,g. In this band the extragalactic gamma-ray background measured by Fermi-LAT~\cite{FermiLAT2015}, the MeV Galactic diffuse emission and the 511\,keV line provide some of the strongest limits on PBH evaporation~\cite{CarrEtAl2010,CarrEtAl2021,Anchordoqui2024More,KorwarProfumo2023}. The absolute normalization of $T_H(M)$ depends on the convention adopted for $M_5$ (Section~\ref{sec:general}), so these mass values are indicative; the steeper $M^{-1/2}$ scaling, which drives the argument, is not. Consequently, for brane-localized 5D black holes with $p=1$, memory burden does not open a new all-dark-matter window below the gamma-ray-limited interval $10^{15}\lesssim M/\mathrm{g}\lesssim10^{21}$~\cite{Anchordoqui2024More}.

More generally, in the burdened phase the photon luminosity is $L_{\gamma,{\rm MB}}(M)=S_D(M)^{-p}L_{\gamma,0}(M)$, and a population with $f_{\rm PBH}=1$ is allowed only if the photon emissivity per unit dark-matter mass remains below the limit $\varepsilon_{\rm lim}(E)$ inferred from the data at $E\sim$ few$\times T_H(M)$:
\begin{equation}
 S_D(M)^{p}\gtrsim\frac{L_{\gamma,0}(M)}{M\,\varepsilon_{\rm lim}\big(E\sim T_H(M)\big)}.
 \label{eq:gammacond}
\end{equation}
This condition must be imposed together with the constraints on the pre-burden phase, during which a fraction $1-q$ of the initial mass is emitted at early times and is constrained by BBN and by CMB anisotropies and spectral distortions~\cite{MontefalconeEtAl2026,ChaudhuriKohriThoss2025,AcharyaKhatri2020,KohriYokoyama2000,KeithEtAl2020}, and with the reactivation of unsuppressed emission in remnants formed through mergers~\cite{DondariniEtAl2025,TsengYeh2025}. Table~\ref{tab:gammaphases} summarizes which observable probes which phase. For $p=2$ the suppression in Eq.~\eqref{eq:gammacond} is far stronger, and the lower survival thresholds reported for rotating 5D black holes ($M_i\gtrsim10^{10}$\,g)~\cite{LeontarisPrampromis2026Five,AhmedLeontaris2026Five} then become possible all-dark-matter candidates only if Eq.~\eqref{eq:gammacond} and the pre-burden limits are satisfied with 5D spectra and brane/bulk emission fractions. Such an analysis has not yet been carried out consistently, and the corresponding mass ranges in Table~\ref{tab:literature} and Fig.~\ref{fig:overview} should be read as survival ranges, not as allowed dark-matter windows. For bulk-localized holes~\cite{Anchordoqui2024Bulk}, the reduced brane photon flux weakens Eq.~\eqref{eq:gammacond}, but the energy lost to the bulk still contributes to the expansion history and is constrained by BBN and the CMB through $\Delta N_{\rm eff}$. Finally, memory burden can also leave an imprint on the GW side if ultralight PBHs briefly dominate the expansion, since the modified evaporation changes the end of that phase and the associated induced GW signal~\cite{BalajiEtAl2024,BhaumikEtAl2024,KohriTeradaYanagida2025}.
\end{revBblock}

\begin{table*}[t]
\centering
\caption{\revB{Observables that constrain memory-burdened PBHs, the phase of the evaporation history they probe, and the change expected when moving from 4D to 5D.}}
\label{tab:gammaphases}

\centering
\color{black}\small
\setlength{\tabcolsep}{4pt}%
\renewcommand{\arraystretch}{1.10}%
\begin{tabular}{@{}p{0.19\linewidth}p{0.15\linewidth}p{0.19\linewidth}p{0.41\linewidth}@{}}
\toprule
\textbf{Observable} & \textbf{Epoch / band} & \textbf{Phase probed} & \textbf{4D $\to$ 5D change} \\
\midrule
BBN light elements\revC{~\cite{Zeldovich1977,Khlopov2010}} & $t\sim1$--$10^{4}$\,s & Pre-burden emission (fraction $1-q$) & Different $\tau(M)$ and $T_H(M)$; brane fraction of hadronic injection \\
CMB anisotropies, $\mu$/$y$ distortions & $z\sim10^{3}$--$10^{6}$ & Pre-burden and early burdened emission & Energy injection rescaled; bulk losses enter $\Delta N_{\rm eff}$ \\
Extragalactic $\gamma$-ray background & $z\lesssim$ few; keV--GeV & Burdened phase & Emission of surviving masses shifted from the TeV band to GeV--keV energies \\
Galactic MeV diffuse emission, 511\,keV line & Today; 0.1--10\,MeV & Burdened phase & Most constraining for heavier ($M\gtrsim10^{12}$\,g) surviving 5D holes~\cite{Anchordoqui2024More} \\
LHAASO, ultra-high-energy cosmic rays & Today; TeV--EeV & Burdened phase & Relevant for 4D windows~\cite{Chianese2025Gamma,TanZhou2026,AmbrosoneEtAl2026}; largely not for 5D \\
Mergers of remnants & Late Universe & Reactivated Hawking emission & Rates depend on clustering and on $D$~\cite{DondariniEtAl2025,TsengYeh2025} \\
\bottomrule
\end{tabular}

\end{table*}

%=======================================================================
\section{Primordial Black-Hole Formation, Abundance, and Dark Matter}
\label{sec:formation}
%=======================================================================

The survival of a primordial black hole and the production of an acceptable cosmological population are separate questions. We first discuss the collapse mechanism and abundance, then establish the mass--frequency correspondence and the conditions under which the conventional formation mapping can be used in a dark-dimension scenario.

\subsection{Formation Mechanisms and Collapse Fraction}
\label{sec:formation-collapse}
In the standard radiation-dominated formation picture, a sufficiently large density contrast on a scale entering the Hubble horizon can collapse into a PBH. An approximate estimate assigns the black-hole mass as a fraction $\gamma$ of the horizon mass,
\begin{equation}
 \begin{gathered}
 \mpbh(t_f)\simeq\gamma M_H(t_f),\\
 M_H=\frac{4\pi}{3}\rho H^{-3},\qquad
 \rho=3\mpl^2H^2.
 \end{gathered}
 \label{eq:horizonmass}
\end{equation}
Thus $M_H=4\pi\mpl^2/H$ during a \revB{4D} Friedmann phase.  The commonly adopted value $\gamma\simeq0.2$ provides a useful
radiation-era benchmark, although the PBH mass also depends on the background equation of state, the perturbation profile,
and the collapse dynamics, including critical scaling near the collapse threshold~\cite{CarrHawking1974,HaradaYooKohri2013,GreenEtAl2004,KuhnelEtAl2016}.

For curvature perturbations $\mathcal R$, the comoving-gauge linear density contrast during radiation domination satisfies approximately
\begin{equation}
 \delta(\bm k,\eta)\simeq\frac{4}{9}\left(\frac{k}{aH}\right)^2\mathcal R(\bm k)
 \label{eq:deltaR}
\end{equation}
up to the transfer function and the convention for the curvature sign. A smoothed variance on comoving scale $R_s$ can therefore be written
\begin{equation}
 \sigma_\delta^2(R_s)=\int d\ln k\,W^2(kR_s)\,
 \frac{16}{81}\left(\frac{k}{aH}\right)^4 T_\delta^2(k,\eta)\PR(k).
 \label{eq:sigma}
\end{equation}
Here $W$ is a smoothing window and $T_\delta$ is the transfer function. \revision{These choices are not innocuous: near the collapse threshold, modest changes in smoothing, the density profile, nonlinear effects, or non-Gaussianity can produce orders-of-magnitude shifts in the inferred PBH abundance} \cite{HaradaYooKohri2013,ByrnesEtAl2012,GreenEtAl2004,KuhnelFreese2017}.

Assuming nearly Gaussian smoothed fluctuations, one obtains the familiar Press--Schechter-type estimate
\begin{equation}
 \begin{gathered}
 \beta(M)\equiv\frac{\rho_{\rm PBH}(t_f)}{\rho_{\rm tot}(t_f)}\\
 \simeq \int_{\delta_c}^{\infty}\frac{d\delta}{\sqrt{2\pi}\sigma_\delta}
 \exp\left[-\frac{\delta^2}{2\sigma_\delta^2}\right]\\
 =\frac12\operatorname{erfc}\left(\frac{\delta_c}{\sqrt 2\sigma_\delta}\right).
 \end{gathered}
 \label{eq:beta}
\end{equation}
The threshold $\delta_c$ depends on the perturbation profile and the collapse physics. In general,  a different numerical value is applied to every mass or background history. More precise approaches use the compaction function, peaks theory, numerical relativity, and critical collapse scaling of the form
\begin{equation}
 M_{\rm PBH}=K\,M_H(\delta-\delta_c)^{\gamma_{\rm crit}},
 \label{eq:criticalcollapse}
\end{equation}
where $K$ and $\gamma_{\rm crit}$ are determined by the equation of state and collapse solutions. Extended mass functions follow even when the primordial enhancement is comparatively narrow \cite{KuhnelEtAl2016,KuhnelFreese2017,GreenEtAl2004}.

Several physical production channels beyond approximately Gaussian inflationary density peaks should be kept distinct. A transient reduction of the sound speed or equation-of-state parameter during a phase transition can alter the collapse threshold and amplify PBH formation without requiring the same primordial power-spectrum peak as in an inflationary mechanism. Collapse of sufficiently small cosmic-string loops and certain defect configurations provides yet another route, with a different relation between PBH mass, formation epoch, and possible accompanying gravitational waves. A recent analysis of the original dark-dimension scenario revisited inflationary fluctuations, phase transitions, and cosmic strings and argued, within the quantum-gravity assumptions of that framework, that the accessible collapsed configurations are generically \revB{5D} \cite{AnchordoquiBedroyaLust2026}. This conclusion is important but is not a universal theorem for arbitrary 6D brane cosmologies, stabilized compactification geometries, or nonstandard ultraviolet completions. 
%A review should therefore present the production mechanism alongside the evaporation assumptions rather than using one mechanism's abundance conversion for all scenarios.

The origin of black-hole spin and charge also depends on the formation channel. Rotating PBHs may acquire angular momentum from aspherical initial conditions and tidal torques, but the resulting distribution $P(J\mid M)$ is model dependent and need not resemble that of astrophysical black holes. Conserved gauge charges and near-extremality raise additional questions: maintaining a small Hawking temperature requires suppression of discharge processes as well as small mass loss, while the allowed charge spectrum depends on the bulk and brane particle content. Consequently, an assumed near-extremal population should be regarded as an input distribution $P(M,J,Q)$ until its cosmological production and evolution have been demonstrated \cite{LeontarisPrampromis2026Five,LeontarisPrampromis2026Six,Anchordoqui2024Extremal}. Therefore, constraints on a realistic PBH population must ultimately be applied to this joint distribution.

For phenomenological studies, a localized enhancement in the curvature spectrum can be modeled by a log-normal profile \cite{PiSasaki2020,Domenech2021}:
\begin{equation}
 \PR(k)=\PR^{\rm CMB}(k)
 +\frac{A_\mathcal R}{\sqrt{2\pi}\sigma_k}
 \exp\!\left[-\frac{\ln^2(k/k_*)}{2\sigma_k^2}\right],
 \label{eq:lognormal}
\end{equation}
where $A_\mathcal R$ is the integrated power in the localized feature, $k_*$ is its central wavenumber, and $\sigma_k$ controls its logarithmic width. This Ansatz is a convenient way to compare PBH production and SIGWs,
but it should not be confused with a derived inflationary model.
A complete inflationary calculation must show how the enhanced small-scale fluctuations arise without spoiling CMB-scale constraints, generating unacceptable non-Gaussianity, or invalidating perturbation theory \cite{PiSasaki2020,InomataNakama2019,Domenech2021}.

\newblue{Such enhancements need not be imposed as purely phenomenological inputs. In a non-supersymmetric hybrid-inflation construction with radiative corrections and a noncanonical kinetic term, an ultra-slow-roll interval can generate sufficiently large small-scale curvature perturbations for PBH formation and accompanying SIGWs \cite{AhmedJunaidZubair2022}. A distinct realization uses the waterfall transition of axionlike hybrid inflation to amplify curvature perturbations and generate PBHs and second-order gravitational waves \cite{AhmedGhoshalZubair2025}. Both examples provide explicit inflationary mechanisms for enhanced power, although neither fixes the compactification or PBH-evaporation sector of the dark-dimension framework considered here.}

\subsection{Abundance and the Mass--Frequency Correspondence}
\label{sec:formation-abundance}
The present-day PBH abundance is commonly summarized by
\begin{equation}
 \fPBH\equiv\frac{\Omega_{\rm PBH}}{\Omega_{\rm DM}},\qquad
 \int d\ln M\,\frac{d\fPBH}{d\ln M}=\fPBH^{\rm tot}.
 \label{eq:frac}
\end{equation}
For PBHs formed during radiation domination and experiencing negligible evaporation and accretion, the ratio $\rho_{\rm PBH}/\rho_r$ grows approximately as $a$ until matter--radiation equality. Thus a very small formation fraction $\beta$ can later correspond to a substantial dark-matter fraction. However, if PBHs lose mass, leave the brane, merge, accrete, or undergo a memory-burden phase, the simple abundance conversion must be replaced by a population evolution calculation. In an extended distribution, constraints on a monochromatic population cannot be applied by comparing only the location of the distribution peak \cite{CarrEtAl2021,KuhnelFreese2017,CarrEtAl2024}.

An often-used radiation-era correspondence between PBH mass and comoving scale is
\begin{equation}
 \begin{gathered}
 \mpbh(k)\simeq 10^{18}\gram
 \left(\frac{\gamma}{0.2}\right)
 \left(\frac{g_*}{106.75}\right)^{-1/6}\\
 \qquad\left(\frac{k}{7\times 10^{13}\,\mathrm{Mpc}^{-1}}\right)^{-2},
 \end{gathered}
 \label{eq:massk}
\end{equation}
which implies
\begin{equation}
 \begin{gathered}
 f_0\simeq 1.55\times10^{-15}\,\mathrm{Hz}
 \left(\frac{k}{\mathrm{Mpc}^{-1}}\right),\\
 f_0\simeq0.11\,\mathrm{Hz}
 \left(\frac{\gamma}{0.2}\right)^{1/2}
 \left(\frac{g_*}{106.75}\right)^{-1/12}\\
 \qquad\left(\frac{\mpbh}{10^{18}\gram}\right)^{-1/2}.
 \end{gathered}
 \label{eq:massfreq}
\end{equation}
Here $f_0$ is the present physical frequency associated with the comoving scale $k$ and the observed SIGW peak can be shifted relative to this reference by the convolution kernel and the shape of $\PR$. Equations~\eqref{eq:massk} and \eqref{eq:massfreq} assume an effectively \revB{4D}, radiation-dominated background at horizon entry, approximately constant relativistic degrees of freedom around the relevant epoch, and the usual horizon-collapse mapping. If the early cosmological expansion is genuinely higher-dimensional, the horizon-mass relation and abundance conversion require rederivation. Moreover, the formation horizon $H_f^{-1}$ and the final black-hole radius $\rH$ are different physical lengths. It is possible to use a \revB{4D} cosmological background while the resulting small PBH experiences higher-dimensional near-horizon evaporation, but the validity of this separation must be carefully checked.

\subsection{Regime of Validity of the Formation Mapping}
\label{sec:windows}
\begin{figure*}[t]
 \centering

  \includegraphics[width=\textwidth,height=.46\textheight,keepaspectratio]{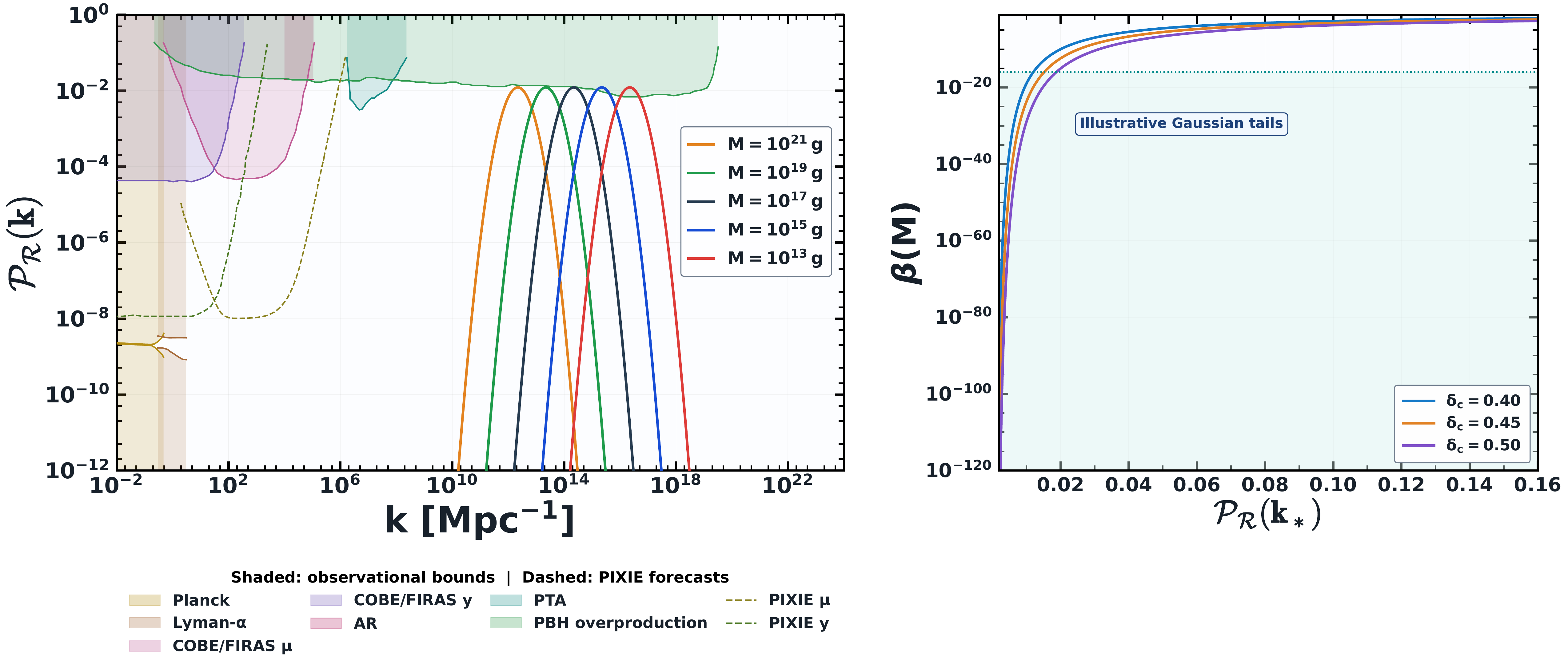}

 \caption{\revision{\textbf{Left:} \revB{Log-normal curvature spectra for five representative PBH masses ($10^{13}$, $10^{15}$, $10^{17}$, $10^{19}$, and $10^{21}\,\mathrm{g}$) as functions of $k$ in $\mathrm{Mpc}^{-1}$. The shaded regions are drawn from the numerical constraint tables for Planck/CMB, Lyman-$\alpha$, COBE/FIRAS ($\mu$ and $y$), AR, pulsar timing arrays (PTA), and PBH overproduction. The two dashed curves show prospective PIXIE $\mu$- and $y$-type spectral-distortion sensitivities.} These overlays collect different observational tests and forecasts; they are not a uniform, point-by-point exclusion on the primordial scalar spectrum. In particular, COBE/FIRAS spectral-distortion limits constrain a weighted integral of small-scale power, PIXIE is a proposed sensitivity, PTA data constrain the tensor signal rather than directly measuring $\mathcal P_{\mathcal R}$, and any PBH-overproduction boundary depends on the collapse prescription and permitted abundance \cite{Planck2018,Fixsen1996,ChlubaErickcekBenDayan2012,KhatriSunyaev2013,NANOGrav2023,HaradaYooKohri2013,CarrEtAl2021}. \textbf{Right:} Gaussian-collapse fraction for several threshold values, illustrating the exponential sensitivity of the benchmark formation fraction to the density variance. This panel is an illustrative benchmark calculation, not an observationally derived constraint on $f_{\rm PBH}$.}}
 \label{fig:formationcheck}
\end{figure*}

Before invoking the mass--frequency conversion, one should verify the semiclassical regime in which the PBH was formed. A simple diagnostic follows directly from Eq.~\eqref{eq:horizonmass} if \emph{four-dimensional radiation-dominated cosmology} is assumed:
\begin{equation}
 H_f\simeq\frac{4\pi\gamma M_{\rm Pl}^2}{M_i}
 \simeq 2.66\times10^{13}\,\mathrm{GeV}
 \left(\frac{\gamma}{0.2}\right)
 \left(\frac{1\,\mathrm g}{M_i}\right),
 \label{eq:Hformation}
\end{equation}
using $M_{\rm Pl}=2.435\times10^{18}\,\mathrm{GeV}$. Requiring this particular effective description to satisfy $H_f<M_D$ would imply approximately
\begin{equation}
 M_i\gtrsim 2.66\times10^{9}\,\mathrm g
 \left(\frac{\gamma}{0.2}\right)
 \left(\frac{10\,\mathrm{TeV}}{M_D}\right).
 \label{eq:formationcutoff}
\end{equation}
For the illustrative $M_6=10\,\mathrm{TeV}$ benchmark, extrapolating a conventional 4D horizon-collapse formula to an initial mass of $10^{-3}\,\mathrm g$ would correspond to a vastly larger formation Hubble scale, outside the assumed low-energy regime. This does \emph{not} exclude a sub-gram 6D PBH produced by another mechanism or in an appropriately modeled higher-dimensional epoch; it shows that such a formation history must be supplied rather than obtained from an unqualified 4D mapping. The same diagnostic can be applied to 5D with its much higher fundamental scale. \revision{The lifetime benchmark, mass--frequency correspondence, and formation-scale diagnostic are collected in the composite overview of Fig.~\ref{fig:overview}; Fig.~\ref{fig:formationcheck} instead emphasizes the primordial log-normal curvature spectra and the strong threshold sensitivity of Gaussian collapse fractions. These are complementary ingredients and neither alone determines a cosmologically viable PBH abundance.}

\revision{The bounds in the left panel of Fig.~\ref{fig:formationcheck} should therefore be read as numerical literature-based guides, not as likelihood contours calculated from the same primordial spectrum. A quantitative comparison must propagate each trial $\mathcal P_{\mathcal R}(k)$ through the relevant observable: a window-function integral for CMB spectral distortions, a collapse and abundance model for PBHs, and second-order tensor transfer functions for pulsar-timing or interferometer data. In particular, an upper shaded ``PBH overproduction'' region is not a universal horizontal threshold on the curvature amplitude.}

A refined abundance calculation should evaluate the smoothing integral rather than identify the variance directly with the peak curvature amplitude. For a window $W(kR)$, the standard radiation-era expression takes the form
\begin{equation}
 \sigma_\delta^2(R)=\frac{16}{81}\int_0^\infty d\ln q\,
 (qR)^4 W^2(qR)\,T^2(qR)\,\mathcal P_{\mathcal R}(q),
 \label{eq:smoothing}
\end{equation}
where the transfer function and appropriate horizon-crossing convention must be specified. In the Gaussian threshold approximation, $\beta(M)\simeq\tfrac12\operatorname{erfc}[\delta_c/(\sqrt2\sigma_\delta)]$, but critical collapse introduces $M_{\rm PBH}=K M_H(\delta-\delta_c)^{\gamma_{\rm crit}}$, broadening the mass spectrum. Because $\beta$ is exponentially sensitive to $\sigma_\delta$ near threshold, modest departures from Gaussian statistics or changes in the profile-dependent threshold can shift $f_{\rm PBH}$ by orders of magnitude \cite{HaradaYooKohri2013,ByrnesEtAl2012,KuhnelEtAl2016,CarrIovinoEtAl2026}.

\revB{Open-system evolution of the primordial scalar state affects this Gaussian collapse estimate only if it changes the scalar two-point covariance; pure dephasing that preserves the power spectrum does not~\cite{AhmedDecoherence2026}.}

The distinctive question for dark dimensions is whether the PBH, once produced, probes the local higher-dimensional geometry. Defining $M_{\rm cross}$ by $\rH(M_{\rm cross})\sim R$, Eq.~\eqref{eq:horizon} gives parametrically
\begin{equation}
 M_{\rm cross}\sim\frac{(D-2)\Omega_{D-2}}{16\pi G_D}R^{D-3}.
 \label{eq:crossmass}
\end{equation}
For $M\ll M_{\rm cross}$, a localized Tangherlini-like description can be appropriate; for $M\gg M_{\rm cross}$, the compact space substantially influences the exterior geometry and the solution is no longer that of an isolated asymptotically flat $D$-dimensional hole. For a given model this comparison should be performed over the full PBH mass range and through its evolution. The issue also affects whether a PBH can move away from the Standard-Model brane and which radiation channels remain available \cite{Anchordoqui2024More,Anchordoqui2024Bulk,EmparanHorowitzMyers2000}.

\begin{revBblock}
The conditions~\eqref{eq:formationcutoff} and \eqref{eq:crossmass} must hold simultaneously if a PBH is to be both formed through the 4D horizon-collapse mapping in a controlled effective theory and described as a localized higher-dimensional black hole. Combining them defines a self-consistency window, summarized in Table~\ref{tab:window}. For the 6D benchmark with $M_6=10\,\mathrm{TeV}$ and $R=1\,\mu$m, the window is $3\times10^{9}\,\mathrm{g}\lesssim M_i\lesssim10^{23}\,\mathrm{g}$; for the cooling-compatible benchmark of Section~\ref{sec:cooling} it is $2\times10^{9}\,\mathrm{g}\lesssim M_i\lesssim2\times10^{22}\,\mathrm{g}$; and for the 5D benchmark it is $5\times10^{4}\,\mathrm{g}\lesssim M_i\lesssim2.5\times10^{23}\,\mathrm{g}$. A third condition is implicit in using the 4D relation~\eqref{eq:horizonmass} at all: the background at formation must itself be \revB{4D}, $H_f\lesssim1/R$. For horizon collapse, the 4D Schwarzschild radius of the newly formed hole is $r_s=2G_4M_{\rm PBH}=\gamma H_f^{-1}$, so the conditions $r_H\lesssim R$ and $H_f\gtrsim\gamma/R$ coincide up to factors of order unity, as reflected by the similar values of $M_{\rm cross}$ and of the mass with $H_f=1/R$ in Table~\ref{tab:cooling}. In other words, a 4D radiation-era formation history can produce a genuinely higher-dimensional black hole only at the edge of its own domain of validity, in agreement with the conclusion of Ref.~\cite{AnchordoquiBedroyaLust2026} that the collapsed configurations are generically higher-dimensional. Sub-gram 6D PBHs, for which Eq.~\eqref{eq:Hformation} gives $H_f\sim10^{16}\,\mathrm{GeV}\gg M_6$, lie many orders of magnitude outside this window. Their horizon radii ($r_H\sim10^{-15}$\,m for $M=10^{-3}$\,g) are far below $R$, so they would be well-defined higher-dimensional black holes~\cite{ArgyresDimopoulosMarchRussell1998}, but their formation requires a genuinely higher-dimensional early epoch, a modified (brane-world) expansion law and a re-derived horizon-mass relation, none of which is supplied by the present framework. We therefore treat sub-gram 6D PBHs as a conditional possibility rather than as a benchmark, and the SIGW frequencies obtained from Eq.~\eqref{eq:massfreq} are not applied to them.
\end{revBblock}

\begin{table*}[t]
\centering
\caption{\revB{Self-consistency window for PBHs formed through 4D horizon collapse ($\gamma=0.2$) and described as localized higher-dimensional black holes. Lower edge from $H_f<M_D$ (Eq.~\eqref{eq:formationcutoff}); upper edge from $r_H<R$ (Eq.~\eqref{eq:crossmass}); last column: mass above which the formation background is \revB{4D}, $H_f<1/R$.}}
\label{tab:window}

\centering
\color{black}\small
\setlength{\tabcolsep}{4pt}%
\renewcommand{\arraystretch}{1.10}%
\begin{tabular}{@{}p{0.40\linewidth}ccc@{}}
\toprule
\textbf{Benchmark} & \shortstack[c]{\textbf{Eq.~\eqref{eq:formationcutoff}:}\\$\bm{M_i\gtrsim}$} & \shortstack[c]{\textbf{Eq.~\eqref{eq:crossmass}:}\\$\bm{M_i\lesssim}$} & \shortstack[c]{$\bm{H_f<1/R}$\textbf{:}\\$\bm{M_i\gtrsim}$} \\
\midrule
5D, $R=1\,\mu$m, $M_5\simeq5.7\times10^{8}$\,GeV & $5\times10^{4}$\,g & $2.5\times10^{23}$\,g & $1.4\times10^{23}$\,g \\
6D, $R=1\,\mu$m, $M_6=10$\,TeV (Refs.~\cite{LeontarisPrampromis2026Six,AhmedLeontaris2026Six}) & $2.7\times10^{9}$\,g & $1.2\times10^{23}$\,g & $1.4\times10^{23}$\,g \\
6D, $R=0.3\,\mu$m, $M_6\simeq16.0$\,TeV (cooling-compatible) & $1.7\times10^{9}$\,g & $2\times10^{22}$\,g & $4\times10^{22}$\,g \\
\bottomrule
\end{tabular}

\end{table*}

Reported dark-matter ranges illustrate the sensitivity to physical assumptions. In the early single-dark-dimension analysis, \revB{an all-dark-matter} interval extending down to approximately $10^{14}\gram$ was discussed \cite{Anchordoqui2022}. A revised gamma-ray analysis for brane-localized PBHs quoted a lower scale near $10^{15}\gram$\revB{ (with an upper end near $10^{21}\gram$, unchanged by memory burden with $p=1$; Section~\ref{sec:gamma})}, while bulk-localized PBHs were found to admit a much lower interval beginning near $10^{11}\gram$ in the same line of work \cite{Anchordoqui2024More,Anchordoqui2024Bulk}. Rotating 5D memory-burden benchmarks have investigated survival at substantially lower masses, approximately $10^{10}\gram$ in the adopted setups \cite{LeontarisPrampromis2026Five,AhmedLeontaris2026Five}. \revB{In the two-dark-dimensions model, a $p=2$ phenomenological prescription was used to explore the survival of PBHs with initial masses down to about $10^{-3}\gram$~\cite{LeontarisPrampromis2026Six,AhmedLeontaris2026Six}. As shown in Section~\ref{sec:windows} and Table~\ref{tab:window}, such masses lie far outside the range in which a 4D formation history is consistent, and their abundance has not been confronted with the pre-burden BBN and CMB limits; they are therefore listed here as a survival result conditional on an unspecified higher-dimensional formation mechanism, not as a candidate dark-matter window.} These statements are \emph{literature-dependent candidate regions}, not a common jointly validated exclusion map. Lifetime survival, a nonvanishing allowed abundance, and the claim $\fPBH=1$ are three distinct levels of inference and should not be conflated.

Current and prospective tests involve several complementary channels. Light PBHs may be constrained by primary and secondary Hawking photons, charged particles, neutrinos, and energy injection affecting BBN\revC{~\cite{Zeldovich1977,Khlopov2010}} and the CMB; heavier PBHs are constrained by gravitational lensing, dynamical effects, and compact-object observations \cite{CarrEtAl2010,CarrEtAl2021,AcharyaKhatri2020,KorwarProfumo2023,NiiKura2019}. The standard constraints must be recomputed if the spectral temperature, total luminosity, particle content, or visible brane fraction changes. In particular, an invisible bulk-emission channel can weaken direct photon limits without eliminating constraints on the total cosmological energy budget or on the PBH mass function. Precision future bounds should follow a common set of observational inputs and apply the same statistical treatment across the 5D and 6D scenarios.

%=======================================================================
\section{Scalar-Induced Gravitational Waves and Detector Prospects}
\label{sec:gws}
%=======================================================================
The cosmological tensor signal associated with the scalar perturbations that create PBHs arises at second order in the perturbative expansion. This mechanism is conceptually separate from Hawking gravitons emitted by individual PBHs, from gravitational waves generated in PBH binary mergers, and from the possible stochastic background produced by PBH clustering or a period of PBH domination. Its importance is that it directly probes the enhanced small-scale curvature spectrum, even in regions where the PBHs themselves are weakly constrained \cite{AnandaClarksonWands2007,BaumannEtAl2007,SaitoYokoyama2009,KohriTerada2018,InomataNakama2019,Domenech2021}.

The phrase ``gravitational waves from PBHs'' encompasses several distinct signals. Second-order \emph{scalar-induced} GWs arise from the primordial perturbations that may later collapse; PBH binary mergers produce a compact-binary background; fluctuations in PBH number density can source GWs if the population temporarily modifies the cosmic expansion; and Hawking gravitons describe a particle-emission channel rather than the same classical tensor spectrum. These mechanisms depend on different inputs and may be relevant in disjoint frequency ranges \cite{AnandaClarksonWands2007,KohriTerada2018,GrossMambriniHaque2025,HeEtAl2024}. Our explicit equations and figures concern the first channel. A multimessenger interpretation should not combine the amplitudes of these processes without evolving the common PBH population and applying the appropriate transfer functions.

In longitudinal gauge, neglecting vector perturbations at first order and using an effectively \revB{4D} Friedmann background, the metric may be written schematically as
\begin{equation}
 \begin{gathered}
 ds^2=a^2(\eta)\Bigl[-(1+2\Phi)d\eta^2+\\
 \qquad\left((1-2\Psi)\delta_{ij}+\frac12h_{ij}\right)dx^i dx^j\Bigr],\\
 \partial_i h_{ij}=h_{ii}=0.
 \end{gathered}
 \label{eq:metricpert}
\end{equation}
Here $\eta$ is conformal time, $\mathcal H=a'/a$, $\Phi$ and $\Psi$ are scalar potentials, and $h_{ij}$ is the transverse--traceless tensor. The equation for a Fourier tensor polarization has the generic form
\begin{equation}
 h_{\lambda}''(\eta,\bm k)+2\mathcal H h_{\lambda}'(\eta,\bm k)+k^2h_{\lambda}(\eta,\bm k)
 =4\,S_{\lambda}(\eta,\bm k),
 \label{eq:wave}
\end{equation}
where $S_{\lambda}$ is quadratic in first-order scalar perturbations. Numerical coefficients depend on the normalization of $h_{ij}$ and the polarization tensors; these conventions must be kept consistent when comparing quoted $\OmGW$ amplitudes.

The solution follows from a retarded Green function. For each tensor polarization,
\begin{equation}
 h_\lambda(\eta,k)=\frac{4}{a(\eta)}
 \int^{\eta}d\tilde\eta\,a(\tilde\eta)
 G_k(\eta,\tilde\eta)S_\lambda(\tilde\eta,k),
 \label{eq:greensol}
\end{equation}
with $G_k$ satisfying the relevant homogeneous wave operator. The source is a convolution of scalar Fourier modes, explaining why the induced GW spectrum samples a range of curvature wavenumbers rather than only a single scale $k_*$ \cite{AnandaClarksonWands2007,KohriTerada2018,PiSasaki2020}.

During a standard radiation epoch and for Gaussian scalar perturbations, a frequently used expression is
\begin{align}
 \overline{\mathcal P_h(\eta,k)}
 &=4\int_0^\infty dv\int_{|1-v|}^{1+v}du\,
 \left[\frac{4v^2-(1+v^2-u^2)^2}{4uv}\right]^2\nonumber\\[-0.1em]
 &\quad\times\PR(ku)\PR(kv)\,\overline{I^2(u,v,k\eta)},
 \label{eq:convolution}
\end{align}
where $v=|\bm q|/k$, $u=|\bm k-\bm q|/k$, and $I$ is the scalar transfer and Green-function kernel. The GW density fraction is conventionally represented as
\begin{equation}
 \OmGW(\eta,k)=\frac1{24}
 \left(\frac{k}{aH}\right)^2\overline{\mathcal P_h(\eta,k)},
 \label{eq:omegasource}
\end{equation}
where the factor $1/24$ corresponds to a standard tensor-power convention. The observable present-day spectrum includes the radiation energy density and the changes in the effective relativistic degrees of freedom,
\begin{equation}
 \OmGW(\eta_0,k)h^2\simeq\Omega_{r,0}h^2
 \newblue{\left(\frac{g_{*,c}}{g_{*,0}}\right)
 \left(\frac{g_{*s,0}}{g_{*s,c}}\right)^{4/3}}
 \OmGW(\eta_c,k),
 \label{eq:omegatoday}
\end{equation}
\newblue{where $g_*$ and $g_{*s}$ are the effective relativistic degrees of freedom for energy and entropy, respectively; the subscripts $0$ and $c$ denote today and the end of efficient scalar sourcing. The separate factors retain entropy-transfer effects that would be lost by identifying $g_*$ and $g_{*s}$ at all epochs.} The epoch $\eta_c$ is chosen after efficient scalar sourcing has ended, while the mode is still described by the radiation-era transfer function \cite{KohriTerada2018,InomataNakama2019,Domenech2021}.

\revB{Quantum-state aspects of the induced background, such as tensor correlations inherited from scalar coherence and covariance attenuation by decoherence, are discussed in Refs.~\cite{AhmedQuantumMemory2026,AhmedEntanglement2026,AhmedDecoherence2026}; they are distinct from the memory-burden effect and are not specific to dark dimensions.}

For the log-normal spectrum in Eq.~\eqref{eq:lognormal}, the induced signal is characterized by an amplitude of order the square of the enhanced scalar power, a characteristic frequency related to $k_*$, and a width governed by $\sigma_k$ as well as by the convolution kernel. The mapping is nonlinear: changing the width changes both the abundance tail entering the PBH calculation and the GW spectral shape. Consequently, a forecast in which $A_\mathcal R$, $k_*$, and $\sigma_k$ vary should recompute the PBH abundance self-consistently, rather than assign the same $\fPBH$ to all power spectra independently \cite{PiSasaki2020,AhmedLeontaris2026Five,AhmedLeontaris2026Six}.

\begin{figure*}[t]
 \centering

 \centering
 \includegraphics[width=\textwidth,height=.46\textheight,keepaspectratio]{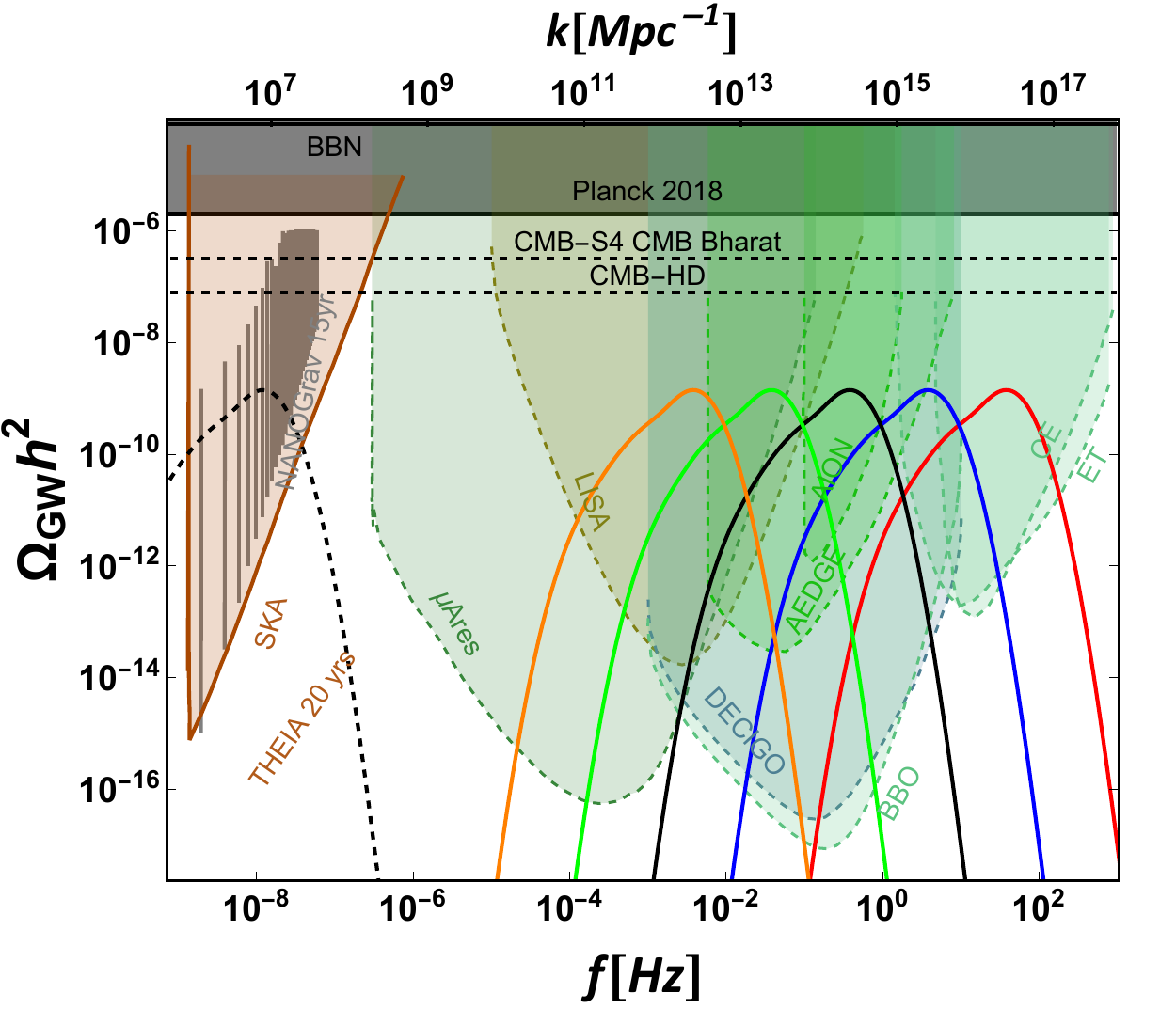}

 \caption{\revision{Scalar-induced GW benchmark spectra for five representative PBH masses ($10^{13}$--$10^{21}\,\mathrm{g}$, solid curves) and an additional $10^{32}\,\mathrm{g}$ comparison spectrum (purple dashed curve). The diamond in the PTA band is an illustrative conversion of the NANOGrav 15-year background amplitude at the reference frequency $f=1\,\mathrm{yr}^{-1}$; it is \emph{not} an exclusion contour or an established PBH detection \cite{NANOGrav2023,NANOGravNewPhysics2023}. The shaded bands indicate approximate frequency coverage of PTA, LISA, DECIGO/BBO, and ET/CE, rather than measured exclusion regions. The dotted LISA, DECIGO, and BBO curves are effective noise-equivalent energy densities, not power-law-integrated sensitivities or discovery thresholds; relevant detector methods and proposals are discussed in Refs.~\cite{RobsonCornishLiu2019,LISA2017,SetoKawamuraNakamura2001,YagiSeto2011,ThraneRomano2013}. All model curves are conventional \revB{4D} radiation-era tensor zero-mode illustrations: a full massive-KK prediction and a frequency-dependent observational likelihood have not been evaluated.}}
 \label{fig:gw}
\end{figure*}

Figure~\ref{fig:gw} compares the radiation-era SIGW spectra for representative PBH masses with illustrative detector frequency coverage and noise-equivalent curves for LISA, DECIGO, and BBO.

In a dark-dimension framework the cosmological GW calculation must be separated into two layers. The first layer concerns the background expansion and initial scalar perturbations. If the relevant epoch is well described by a \revB{4D} Friedmann universe, conventional scalar transfer functions can provide an appropriate leading calculation, even if the PBHs formed at the same epoch are small enough to have higher-dimensional near-horizon geometry. The second layer concerns gravitational tensor propagation: compactification produces a massless \revB{4D} graviton together with a tower of massive KK tensor states. Whether these states are dynamically sourced depends on the tensor action, boundary conditions, field overlaps, and the physical momentum at production \cite{MaartensKoyama2010,DuEtAl2021,Hinterbichler2012,AhmedLeontaris2026Six}.

Schematically, on a flat toroidal compactification one may write
\begin{equation}
 h_{ij}(x,y)=\sum_{\bm m}h_{ij}^{(\bm m)}(x)\,Y_{\bm m}(y),
 \qquad m_{\bm m}^2=\frac{|\bm m|^2}{R^2},
 \label{eq:kkh}
\end{equation}
where $\bm m$ has $n$ integer components. The corresponding effective \revB{4D} tensor equations take the schematic form
\begin{equation}
 {h_{\lambda}^{(\bm m)}}''+2\mathcal H{h_{\lambda}^{(\bm m)}}'
 +\left(k^2+a^2m_{\bm m}^2\right)h_{\lambda}^{(\bm m)}
 =4S_{\lambda}^{(\bm m)}.
 \label{eq:kkwave}
\end{equation}
The term $a^2m_{\bm m}^2$ indicates that massive modes cannot generally be obtained by simply copying the massless radiation-era kernel. The massive Green function differs, its oscillation frequency is modified, and the observable signal may include additional polarization and projection effects. A formal sum over KK contributions is
\begin{equation}
 \OmGW^{(D)}(k)=\OmGW^{(0)}(k)
 +\sum_{\bm m\neq\bm0}\OmGW^{(\bm m)}(k),
 \label{eq:fullkk}
\end{equation}
with $\OmGW^{(0)}$ reducing to the usual \revB{4D} SIGW result only under the appropriate zero-mode and background assumptions. The formal expression does not by itself constitute a full numerical $D$-dimensional prediction; one must solve for each accessible mode and include the source overlap and any damping or redshifting of massive states \cite{AhmedLeontaris2026Six,MaartensKoyama2010,DuEtAl2021}.

\revision{There are two distinct thresholds that should not be conflated. The comparison $H_{\rm form}\sim1/R$ in Fig.~\ref{fig:overview} is an effective-theory diagnostic for the \emph{background formation history} obtained from the \revB{4D} radiation-era horizon-mass relation. Excitation of a massive tensor, by contrast, depends on its physical source momentum and the mode overlap. The numerical boundary in a PBH mass--frequency diagram therefore cannot substitute for a calculation of the massive-tensor source.}

A useful qualitative threshold compares the physical production momentum $k/a_*$ with the KK mass $m_{\rm KK}\sim1/R$. When $k/a_*\ll1/R$, the first massive tensor states are harder to excite, so the massless zero mode often provides a controlled leading description. If $k/a_*\gtrsim1/R$, additional KK modes may need to be included. The epoch $a_*$ is part of the calculation, and the boundary must not be identified solely by comparing a present-day detector frequency to $1/(2\pi R)$. In the benchmark two-dark-dimensions analysis of Ref.~\cite{AhmedLeontaris2026Six}, a reference transition was discussed near $f_{\rm KK}\sim1.2\times10^{-4}\,\mathrm{Hz}$ for its adopted compactification and cosmological mapping. The reported value is model-specific, and the radius versus circumference convention should be checked before using it quantitatively.

\revision{Observed and projected sensitivity should be distinguished even when plotted on the same $\Omega_{\rm GW}$ axis. For example, the O3 isotropic LIGO--Virgo--KAGRA analysis reported $\Omega_{\rm GW}\leq 5.8\times10^{-9}$ (95\% credible level) for a \emph{flat} background with most sensitivity in its stated ground-based band \cite{LVK_O3_2021}. That conditional result is not a horizontal, all-frequency exclusion on a narrow SIGW peak, nor is it a line displayed in Fig.~\ref{fig:gw}. Similarly, BBN and Planck limits on $\Delta N_{\rm eff}$ constrain an integral $\int d\ln f\,\Omega_{\rm GW}(f)h^2$ under assumptions about the primordial spectrum and cosmological history; these integral bounds are not plotted in \revB{Fig.~\ref{fig:gw}} and should be imposed separately, rather than interpreted as frequency-independent exclusion lines \cite{Planck2018}.}

Detector reach should also be described precisely. Pulsar timing arrays probe very low frequencies and have reported evidence for a common-spectrum gravitational-wave process, but the spectral origin remains open to interpretation \cite{NANOGrav2023,NANOGravNewPhysics2023,EPTA2023}. LISA is designed for millihertz-band gravitational waves and can constrain backgrounds associated with some small-scale primordial features \cite{LISA2017,RobsonCornishLiu2019}. DECIGO and BBO concepts target frequencies around the decihertz range and above, potentially complementing LISA \cite{SetoKawamuraNakamura2001,YagiSeto2011}. The comparison of a predicted $\OmGW h^2$ curve with a detector's raw strain noise is not a valid discovery forecast; one needs the transfer response, integration time, foregrounds, overlap reduction functions, and the statistical definition of the reported sensitivity \cite{ThraneRomano2013}.

If an experimental configuration and noise model are specified, a simple Gaussian stochastic-background forecast can be summarized using a Fisher information matrix. With model parameters $\theta_i$ and a frequency-dependent effective variance, a schematic expression is
\begin{equation}
 \begin{gathered}
 F_{ij}=\sum_{f\text{ bins}}
 \frac{\partial_i\OmGW(f;\bm\theta)\,\partial_j\OmGW(f;\bm\theta)}
 {\sigma_\Omega^2(f)} ,\\
 \mathrm{Cov}(\theta_i,\theta_j)\simeq(F^{-1})_{ij}.
 \end{gathered}
 \label{eq:fisher}
\end{equation}
A corresponding continuous-frequency formulation includes the observing time and channel correlations. The inverse Fisher matrix gives a local approximation around an assumed fiducial model; it need not describe disconnected parameter regions or strongly non-Gaussian posteriors. This matters for corner plots, which may suggest very precise constraints if the forecast fixes the PBH abundance, adopts a fixed power-spectrum shape, or neglects correlations with foreground or cosmological parameters \cite{TegmarkEtAl1997,ThraneRomano2013,AhmedLeontaris2026Five,AhmedLeontaris2026Six}. A review should therefore present original published Fisher forecasts as results of their stated likelihood assumptions, not as unconditional performance guarantees for the instruments.

A reproducible, dimensionless test spectrum is obtained by adopting a log-normal small-scale curvature feature,
\begin{equation}
 \begin{gathered}
 \mathcal P_{\mathcal R}(k)=\frac{A_{\mathcal R}}{\sqrt{2\pi}\Delta}
 \exp\!\left[-\frac{\ln^2(k/k_p)}{2\Delta^2}\right],\\
 \boldsymbol\theta=
 \left(\log_{10}\frac{M_p}{\mathrm g},\log_{10}A_{\mathcal R},\Delta\right).
 \end{gathered}
 \label{eq:forecastmodel}
\end{equation}
The benchmark is a phenomenological initial condition, not a prediction of compactification, and its normalization convention should be compared carefully with works in which $A_{\mathcal R}$ denotes the \emph{peak height} rather than the integrated log-normal area. In the purely Gaussian, radiation-era calculation the induced spectrum depends quadratically on the curvature amplitude at fixed width, $\Omega_{\rm GW}\propto A_{\mathcal R}^2$. It depends on $M_p$ through the peak wavenumber and hence the horizontal displacement of the GW feature. For the same reason the memory exponent $p$ is \emph{not} a direct parameter of the standard zero-mode SIGW convolution; it enters a joint analysis only through an additional relation among formation, abundance, and black-hole evolution. Without such a relation, reporting a Fisher constraint on $p$ from the induced spectrum alone would overstate the information contained in the signal.

\begin{figure*}[t]
 \centering

 \centering
 \includegraphics[width=\textwidth,height=.46\textheight,keepaspectratio]{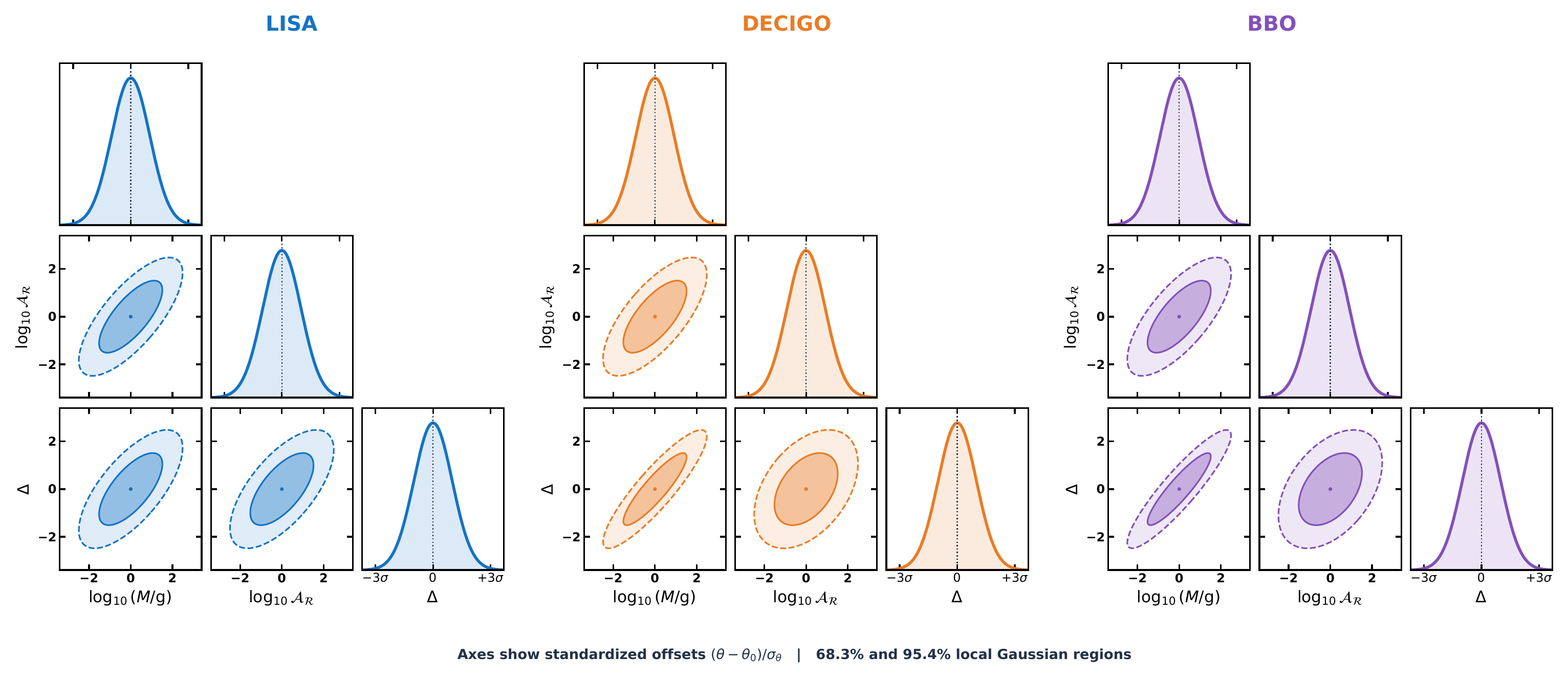}

 \caption{Illustrative three-detector Gaussian Fisher-covariance corner plots for the log-normal radiation-era scalar-induced GW zero-mode model. The constrained parameter vector is $(\log_{10}(M_p/{\rm g}),\log_{10}A_{\mathcal R},\Delta)$; a direct constraint on the evaporation memory exponent $p$ is \emph{not} inferred from the standard SIGW spectrum. Different colors distinguish LISA, DECIGO, and BBO. One- and two-dimensional marginalized Gaussian contours are shown in standardized local-displacement coordinates (68.3\% and 95.4\% nominal regions), not as published mission-team likelihood surfaces. The toy effective-noise Fisher prescription is defined in Eq.~\eqref{eq:fisherbench}; the figures neglect full instrument response, foreground covariance, and massive KK excitations.}
 \label{fig:fisher}
\end{figure*}

For the illustrative Gaussian calculation used in Fig.~\ref{fig:fisher}, the effective energy-density noise curve is expressed schematically as $\Omega_{{\rm noise},X} h^2=(2\pi^2/3H_0^2) f^3 S_{n,X}(f)h^2$, where $S_{n,X}$ is a model of an instrument's effective one-sided strain-noise power spectral density. One then evaluates, for an observation time $T_{\rm obs}$,
\begin{equation}
 \begin{gathered}
 F_{ij}^{\rm bench}=T_{\rm obs}\int_{f_{\min}}^{f_{\max}}\!df\,
 \frac{\partial_{\theta_i}\Omega_{\rm GW}(f)\,
       \partial_{\theta_j}\Omega_{\rm GW}(f)}
      {[\Omega_{\rm noise}(f)+\Omega_{\rm GW}(f)]^2},\\
 \boldsymbol\Sigma_{\rm bench}=({\bf F}^{\rm bench})^{-1}.
 \end{gathered}
 \label{eq:fisherbench}
\end{equation}
This is a \emph{transparent toy information measure}; it does not include instrument channel cross-covariances, a calibrated response/overlap reduction function, confusion backgrounds, correlated noise, parameter-dependent covariance, or the likelihood of a resolved astrophysical population. It must not be substituted for a mission team's \revB{stochastic gravitational-wave background (SGWB)} parameter forecast. In particular, the curves compared with the signal in Fig.~\ref{fig:gw} are noise-equivalent energy densities, not power-law-integrated sensitivity curves; a spectral crossing is not a discovery criterion \cite{ThraneRomano2013,RobsonCornishLiu2019,SetoKawamuraNakamura2001,YagiSeto2011,PernaEtAl2024}.

At least three additional degeneracies deserve attention in a future likelihood analysis. First, the PBH abundance depends exponentially on the near-threshold scalar probability distribution, so uncertainties in non-Gaussianity and the collapse threshold can dominate over the formal Fisher error on $A_{\mathcal R}$. Second, changes in the radiation-to-matter transition or reheating history can shift and reshape the spectrum in ways partially degenerate with the peak wavenumber and width. Third, when physical production energies reach a KK threshold the model predicts new tensor degrees of freedom, but their source overlap and cosmological propagation require an actual higher-dimensional perturbation solution; an arbitrary multiplicative KK ``boost'' would not be a reliable forecast. These qualifications are particularly pertinent when comparing sharply localized signals with broader spectra and when interpreting optimistic percent-level errors reported under more restrictive fiducial assumptions \cite{Domenech2021,PernaEtAl2024,GrossMambriniHaque2025,AhmedLeontaris2026Five,AhmedLeontaris2026Six}.

Other early-universe histories can modify both PBH production and SIGWs. If the universe experiences an early matter-dominated phase or a sharp transition in the effective equation of state, the scalar transfer function, production time, and final GW amplitude may differ markedly from the standard radiation-era result \cite{InomataEtAl2019,Domenech2021}. Entropy production can dilute the PBH fraction and change the mass--frequency relation; non-Gaussian scalar fluctuations can modify the PBH abundance much more strongly than the tensor spectrum. These effects are particularly relevant when cosmological formation is inferred from extremely light PBHs in a \revB{6D} model. The absence of a fully determined inflationary and reheating sector means that GW spectra obtained from a chosen log-normal curvature peak should be read as predictive \emph{conditional} benchmarks, not unique signatures of the extra-dimensional construction.

%=======================================================================
\section{Discussion, Conclusions, and Collider Outlook}
\label{sec:discussion}
%=======================================================================
The dark-dimension proposal offers an unusually direct route from ultraviolet-motivated conjectures to concrete astrophysical observables. In general $D=4+n$ dimensions, the compactification volume controls the effective Planck scale, while the number of dimensions fixes the leading mass powers of black-hole radius, entropy, temperature, and Hawking lifetime. 
The \revB{5D and 6D} scenarios offer distinct phenomenological possibilities. A key difference lies in the
fundamental gravitational scale: a single dark dimension typically implies a high intermediate scale, whereas two large
compact dimensions can bring it down to the multi-TeV range for suitable compactification radii and geometry.
This difference shapes the PBH evaporation law, the species and energy scales involved, and the collider phenomenology. However, the integer $n$ alone does not determine the dark-matter abundance or observable emission spectrum; brane versus bulk localization, rotation, charge, greybody factors, the compactification geometry, and the early thermal history remain indispensable ingredients \cite{Anchordoqui2022,Anchordoqui2024More,Anchordoqui2024Bulk,Anchordoqui2025Two,EmparanReall2008}.

\revB{The memory-burden effect is the most consequential, and also the least established, ingredient of the recent literature. It is a hypothesis motivated by prototype many-body models, not a derived property of black holes, and its onset, transition and index $p$ are presently free inputs (Section~\ref{sec:mb-status}). If such an entropy-dependent suppression operates, it can greatly extend the survival of small PBHs in both 5D and 6D. However, because 5D black holes that survive to the present radiate below the TeV band, where gamma-ray limits are much stronger than in the 4D memory-burden window, memory burden does not automatically rescue the 5D dark-matter window: for brane-localized holes with $p=1$, diffuse gamma-ray limits leave the all-dark-matter interval $10^{15}$--$10^{21}$\,g unchanged~\cite{Anchordoqui2024More}, and lower survival thresholds obtained with $p=2$ must still be confronted with sub-TeV gamma-ray, BBN and CMB limits computed with higher-dimensional spectra (Section~\ref{sec:gamma}). Likewise, sub-gram 6D PBHs lie outside the mass range in which a 4D formation history and a higher-dimensional black-hole description are simultaneously consistent (Table~\ref{tab:window}), and a cooling-compatible 6D compactification requires $R\lesssim0.3\,\mu$m (Section~\ref{sec:cooling}). Near-extremality and rotation offer further mechanisms for changing evaporation rates, but these should not be treated as identical to an entropy suppression. A long lifetime is a necessary rather than sufficient criterion for all-dark-matter viability~\cite{DvaliEtAl2020,DvaliEtAl2024,AlexandreEtAl2024,LeontarisPrampromis2026Five,LeontarisPrampromis2026Six}.}

The GW connection provides a complementary path to testing the primordial origin of such objects. Scalar-induced spectra are determined by the curvature perturbations and cosmological transfer functions, whereas black-hole lifetimes determine which portions of a primordial population remain observable today. A joint fit would therefore test the compatibility of three ingredients: a viable primordial spectrum, a consistent PBH abundance and evaporation history, and a gravitational-wave background compatible with current limits and future detector sensitivity. In higher-dimensional cosmologies this should be followed by a systematic treatment of KK tensor modes, including their excitation, propagation, effective polarizations, and detector response. Such studies will be necessary before a potential SIGW detection can be interpreted as specific evidence for \revB{5D or 6D} gravity \cite{KohriTerada2018,Domenech2021,AhmedLeontaris2026Five,AhmedLeontaris2026Six}.

An especially useful outcome of placing the results side by side is an explicit hierarchy of inferential claims. A measured SGWB spectrum compatible with an enhanced small-scale curvature peak would support an early-universe scalar source, but would not uniquely identify PBHs. A PBH abundance inference additionally requires a collapse prescription, mass function, and cosmological history. Identifying the surviving population with \emph{higher-dimensional} PBHs requires $r_H/R$ and the gravitational cutoff to be computed at the relevant epochs; identifying a late-emission deficit with \emph{memory burden} demands an independent description of charge, spin, particle thresholds, and brane/bulk energy loss. Finally, the visibility of massive KK tensors is a further dynamical question rather than a direct consequence of the compact length alone. The combined framework is scientifically valuable precisely because its assumptions can be tested by different classes of observations.

The distinction between review synthesis and new constraints is also important. \revision{Figures~\ref{fig:overview} and \ref{fig:kkmodes} summarize the lifetime, compactification, KK-counting, and regime-of-validity benchmarks, while Fig.~\ref{fig:thermo} collects the geometric and thermodynamic diagnostics;} Fig.~\ref{fig:formationcheck} compares curvature-spectrum inputs with Gaussian formation sensitivity; Fig.~\ref{fig:gw} shows the noise-equivalent GW detector comparison; and Fig.~\ref{fig:fisher} illustrates the local Gaussian parameter correlations under one deliberately simplified stochastic likelihood. None of these figures replaces a complete reevaluation of the published observational likelihoods. A stringent future analysis would jointly sample the parameters specifying compactification, PBH formation, radiating degrees of freedom, and the primordial spectrum, and test them against electromagnetic, cosmological, GW, and terrestrial data.

The principal open theoretical questions concern the ultraviolet derivation of the compactification and memory-burden prescriptions; the stability and localization of black holes relative to a brane; the production mechanism for charged or highly spinning primordial configurations; the evolution of an extended mass function through evaporation; and the consistent tensor perturbation theory across the KK threshold. The observational agenda is equally clear: global constraints should be recomputed with the higher-dimensional spectra rather than transplanted unchanged from 4D, while gravitational-wave detector projections should be cast in terms of measured likelihoods and foreground assumptions. These questions make higher-dimensional PBHs promising laboratories for quantum gravity, even if their ultimate contribution to dark matter turns out to be subdominant.

Finally, collider searches can provide an independent test in constructions where the fundamental gravity scale is sufficiently low, most naturally in representative 6D scenarios. If partonic center-of-mass energies exceed an appropriately semiclassical threshold, microscopic black holes might be produced with a geometric partonic cross-section $\hat\sigma\sim\pi\rH^2$ and subsequently decay into high-multiplicity visible final states plus possible bulk missing energy \cite{GiddingsThomas2002,DimopoulosLandsberg2001,GiudiceRattazziWells1999,YoshinoRychkov2005,Kanti2004,FCC2019,Benedikt2022}. These estimates require parton-distribution convolution, a careful threshold prescription, greybody emission rates, showering, and detector simulation; an order-of-magnitude geometric cross-section is not a robust experimental rate. For the 5D intermediate-scale scenario such production is inaccessible to conventional colliders, whereas a multi-TeV 6D realization may offer future reach. Collider information would therefore complement rather than replace PBH abundance and stochastic-GW tests, furnishing a useful multimessenger consistency check on extra-dimensional gravity. \revB{For the cooling-compatible benchmark $M_6\simeq16\,\mathrm{TeV}$ (Section~\ref{sec:cooling}), microscopic black-hole production lies beyond the reach of the LHC, and a $100\,\mathrm{TeV}$ hadron collider would probe only the lowest-mass tail~\cite{FCC2019,Benedikt2022}.}

\section*{Data availability}
The numerical calculations, Jupyter notebooks,
figure-generation codes, and supporting materials
associated with this review are available at
\url{https://github.com/WaqasAhmedmit/Dark-Dimensions-PBH-Gravitational-Waves}.
The repository contains computational resources for
reproducing the illustrative results and figures
presented in this work.

\newpage

\begin{widetext}

\section*{Abbreviations}

\begin{center}
\revB{The following abbreviations are used in this manuscript:}

\vspace{0.3cm}

\renewcommand{\arraystretch}{1.15}

\begin{tabular}{@{}ll@{}}
BAO     & baryon acoustic oscillations\\
BBN     & Big Bang nucleosynthesis\\
BBO     & Big Bang Observer\\
CE      & Cosmic Explorer\\
CMB     & cosmic microwave background\\
DECIGO  & DECi-hertz Interferometer Gravitational-wave Observatory\\
DESI    & Dark Energy Spectroscopic Instrument\\
DM      & dark matter (figure legends only)\\
ET      & Einstein Telescope\\
GW      & gravitational wave\\
KK      & Kaluza--Klein\\
LISA    & Laser Interferometer Space Antenna\\
MB      & memory burden (figure legends only)\\
PBH     & primordial black hole\\
PTA     & pulsar timing array\\
SGWB    & stochastic gravitational-wave background\\
SIGW    & scalar-induced gravitational wave\\
SKA     & Square Kilometre Array\\
4D/5D/6D & four-/five-/six-dimensional
\end{tabular}

\end{center}

\end{widetext}

\begingroup\sloppy

\endgroup

\end{document}